\documentclass[sigconf]{acmart}
\usepackage{booktabs}
\usepackage{tabularx}
\usepackage{colortbl}
\newcolumntype{Y}{>{\raggedright\arraybackslash}X}
\usepackage{graphicx}
\setcopyright{none}\acmDOI{}\acmISBN{}\acmYear{2027}
\acmConference[CHI 2027]{ACM CHI Conference on Human Factors in Computing Systems}{May 10-14, 2027}{Pittsburgh, PA, USA}
\renewcommand\footnotetextcopyrightpermission[1]{}
\begin{document}
\title[What Support Is Needed Now?]{What Support Is Needed Now? Deriving and Evaluating Wayfinding Support Policies from Support-Worker Practice with Adults with Intellectual Disability}
\author{Sean Baek}
\affiliation{%
  \institution{Queensland University of Technology}
  \city{Brisbane}
  \country{Australia}}
\email{sean.baek@hdr.qut.edu.au}
 
\author{Joel Harman}
\affiliation{%
  \institution{Queensland University of Technology}
  \city{Brisbane}
  \country{Australia}}
\email{ja.harman@qut.edu.au}
 
\author{Laurianne Sitbon}
\affiliation{%
  \institution{Queensland University of Technology}
  \city{Brisbane}
  \country{Australia}}
\email{l.sitbon@qut.edu.au}
 
\renewcommand{\shortauthors}{Baek et al.}
\begin{abstract}
Wayfinding technologies can guide people with cognitive support needs along a route, but the support workers (SWs) who walk with them also decide, moment by moment, what support is needed. We asked how that practice could become support policies, and how they should be evaluated. We observed adults with intellectual disability walking with their usual SWs and identified 151 support episodes, most of which adapted support to the person and situation rather than to route progress alone. Grouping the episodes by function gave 15 policies, implemented in an AR wayfinding system. Practising SWs first marked, on video without the system's interventions, where they would have supported, then rated those interventions. They judged most necessary, yet had proposed the same support in about a third of cases. An exploratory first use with five intended users showed where policies need adaptation and where support still passes to a person.
\end{abstract}


\maketitle

\section{Introduction}

Wayfinding is a routine part of everyday life, but it places substantial demands on cognition. Successful wayfinding requires a person to maintain a destination in mind, relate their current position to the surrounding environment, make decisions at junctions, monitor whether the journey is progressing as intended, and recognise when they have arrived~\cite{monmonier1977,passini1981}. These processes rely on spatial representation, memory, executive function, and attention, and they become more difficult when a journey unfolds in unfamiliar or dynamic public environments~\cite{postma2016,hervas2013}. For people with cognitive support needs, difficulties in these processes can affect their ability to navigate independently~\cite{delgrange2020,gazova2012} and can increase reliance on other people for support during travel~\cite{delgrange2020}. Our prior co-design of an augmented reality (AR) wayfinding application with adults with intellectual disability made this reliance visible: interactions with the prototype, and the support provided alongside it, highlighted situations in which route guidance alone did not address the support participants needed during wayfinding.
 
Support workers (SWs) often play an important role in this support~\cite{gillovic2024}. During an accompanied journey, an SW may provide a direction before the person hesitates, warn about uneven ground or approaching people, prompt the person to recall a familiar route, or provide reassurance when they appear uncertain. Importantly, they also know when to wait to allow the person to make a decision themselves, which is an important part of (re)gaining independence~\cite{mansell2012,bircanin2021}. They may also provide support that is not directly concerned with route progress~\cite{ellis2023,wang2026proxy}, such as managing attention, responding to questions, or sustaining conversation. Support during wayfinding therefore involves more than communicating where to go next. It also involves ongoing decisions about what kind of support is appropriate in the situation, how it should be given, and when it should be withheld.

Previous research has developed a range of assistive wayfinding technologies for people with cognitive support needs. These systems have simplified or personalised directions, delivered prompts at decision points, detected and corrected route errors, supported destination recognition and arrival, and increasingly incorporated information about the user and the surrounding environment~\cite{liu2009,chang2010,gomez2015,viswanathan2011,teipel2016}. Other work has considered broader forms of assistance, including reassurance, attention support, social interaction, and escalation to another person~\cite{viswanathan2011,teipel2016,sejunaite2017,wang2026proxy,gomez2015,carmien2008}. However, these capabilities have generally been introduced as individual system functions or requirements. Less is known about how a broader set of support behaviours can be derived systematically from the support that people actually receive during accompanied journeys, and how those behaviours should be translated into policies that can be computationally implemented and evaluated.

This paper addresses this gap by grounding wayfinding support policies in observed SW practice and then examining how those policies perform when implemented in an interactive wayfinding application. In this paper, a support policy is a decision rule about what support the system should provide and in which situations. The support and the situations come from observed practice; the conditions under which the system acts in a given moment were set in implementation (Section 5). Each policy is grounded in a kind of support observed in SW practice and the situation in which it occurred. For example, providing a direction when a person reaches a turn is a simple policy used in existing wayfinding systems~\cite{liu2009,chang2010}. Policies can be implemented as fixed rules, used to guide AI decisions, or used to filter AI-generated suggestions. We use runtime to mean while the system is in use, rather than while it is being designed or configured. By deriving the policies from that practice and then having practising SWs assess and intended users try them, this paper brings the SW's perspective into the design and evaluation of support policies, and shows where the resulting policies hold, where they need adjustment, and where support still passes to a person.

The empirical studies reported here focus on adults with intellectual disability who receive support during community wayfinding. To understand how this support occurs in practice, we first observed 14 participants walking in the community with their usual SWs and identified 151 episodes of support. These episodes were grouped by function to derive 15 support policies, each linked to the situation in which the support occurred. The policies were then implemented in an AR wayfinding prototype. Ten practising SWs evaluated the implemented interventions in two phases: they first watched the situations without the system's interventions and marked where and how they themselves would provide support, and then rated the implemented interventions for necessity, timing, wording, and support type. Finally, five participants from the initial observation phase trialled the prototype on a real route, four of them with the implemented policies.

The study makes three contributions. First, it provides an empirical account of support during accompanied community wayfinding, showing that much of SW support concerns adapting support to the person and situation rather than route progress alone, and derives 15 support policies from this practice. Second, it provides a nuanced evaluation of how these practice-derived policies were implemented in a rule-based runtime in which a language model decides only whether to act on two kinds of candidate, showing that SWs judged most interventions to be necessary while also identifying where timing, wording, handover, and destination definition required adjustment. The two-phase assessment additionally showed that interventions judged appropriate when presented were not always the same interventions that raters independently proposed. Third, first use with intended users provides a case study of how the policies operate in practice, where further adaptation is needed, and where support continues to involve another person.

\section{Related Work}

This section first examines existing knowledge on the demands that wayfinding places on people with cognitive support needs, and the ways in which assistive wayfinding technology research has addressed them. It then considers how systems have decided when to intervene and how those decisions have been evaluated, and finally motivates why the present work grounds support policies in observed support practice. Throughout the paper we use cognitive support needs as a functional umbrella for the broader literature rather than as a diagnostic category, and we draw on studies of intellectual disability, acquired brain injury, dementia, and mild cognitive impairment where they address support needs in wayfinding, without treating these groups as a single population.

\subsection{Wayfinding and cognitive demands}

Wayfinding is often perceived as a simple and well-understood process, but this apparent simplicity masks considerable cognitive demands~\cite{farr2012}. Researchers have characterised wayfinding as a multi-stage process involving orientation, route decision, route monitoring, and destination recognition~\cite{monmonier1977}, and as a form of spatial problem solving in which environmental information from present and past experience is processed, decisions and plans are formed, and those plans are carried out through behaviour~\cite{passini1981}. Successful wayfinding therefore depends on the continuous integration of several cognitive processes while the person is moving.

For people with cognitive support needs, different parts of this process can require support. Impairments to spatial representations or related cognitive abilities can lead to substantial difficulties in finding one's way~\cite{postma2016}. Studies across these groups have described difficulty relating directions or a map to what is seen from the path~\cite{hervas2013}, recognising landmarks without connecting them into a route~\cite{delgrange2020}, and keeping track of the destination and the current position, particularly when a journey no longer matches the expected route. Public spaces add a further demand. Moving vehicles, other people, and obstacles require continuous attention and timely interpretation, which research on situational awareness treats as a task in its own right~\cite{endsley1995}, and maintaining orientation becomes considerably more demanding outside familiar environments~\cite{hervas2013}. These difficulties also have consequences beyond the journey itself. People with cognitive disabilities often avoid going out, apparently for fear of getting lost, and may give up difficult journeys, which limits their access to leisure and social activities~\cite{delgrange2020}.

\subsection{Assistive wayfinding technology: from route guidance to broader support}

Research on assistive wayfinding technology has addressed these demands mainly by building systems that reduce what the person has to work out for themselves. Some proposed systems have simplified or personalised directions, prompted at decision points, and detected and corrected departures from a route~\cite{liu2009,chang2010}. Others have supported destination recognition and arrival confirmation, let the user alert a caregiver~\cite{gomez2015}, or planned escalation to another person~\cite{carmien2008}. Augmented reality (AR) has received particular attention because placing guidance directly over the environment reduces the need to translate an abstract map into the physical scene~\cite{kim2009windshield}. Comparative studies with people with intellectual disability found better navigation with AR than with paper or digital maps~\cite{mcmahon2015,mcmahon2015jset}. Head-mounted AR prototypes have also been co-designed with adults with autism and intellectual disability~\cite{westin2024}. Reviews of AR guidance report benefits for cognitive load and for awareness of the surroundings, although most of the evidence comes from populations without cognitive support needs~\cite{qiu2025,woodward2022}.

The scope of support has also widened beyond providing a prompt for the next direction. NOAH modelled the user's awareness and responsiveness to decide when to prompt, and sensed the environment to avoid collisions~\cite{viswanathan2011}. Teipel et al.~\cite{teipel2016} proposed assistance that adapts to the user's intentions, stress, and abilities. Rink et al.~\cite{rink2023}, drawing on what trainers do, specified quiz, reward, and mute modes that hold route information back. Requirements elicited from professionals, caregivers, and support workers have extended what a navigation system should offer to wellbeing check-ins and social interaction~\cite{wang2026proxy}. Evaluations point the same way. Older adults with mild cognitive impairment followed head-up guidance correctly 94\% of the time, yet most still needed intermittent reassurance~\cite{sejunaite2017}. Section 4.4 compares each policy we derive in this study with the closest of these systems.

Taken together, prior work shows that wayfinding support can extend beyond route instructions to the user, the environment, and broader support needs. Interview studies across disability groups likewise report that what people want from wayfinding technology includes the kind of assistance and the experience of the journey, not only the route~\cite{gupta2020}. Less understood is how such a repertoire should be derived from support as it is actually practised during a journey. We found no prior work on wayfinding support that derived a runtime support repertoire from moment-to-moment observation of accompanied SW practice and based runtime policies on the situations in which each form of support occurred.

\subsection{Support as a decision about when to intervene}

Knowing what support is available does not determine when it should be enacted. A system that acts without an explicit request has to decide whether the situation calls for intervention and whether acting now helps more than it disrupts. Mixed-initiative interaction framed this as weighing the expected value of acting against the cost of interrupting, under uncertainty about what the user is doing~\cite{horvitz1999}. Research on interruption has since examined when and how a system should interrupt~\cite{mcfarlane2002,iqbal2008}, and guidelines for human-AI interaction advise timing services to the user's current task and context~\cite{amershi2019}. Just-in-time adaptive interventions treat the timing of support as part of the intervention itself~\cite{klasnja2012}.

Across cognitive assistance and assistive wayfinding, this decision has been made in increasingly situation-sensitive ways. Early systems tied directions to the user's location and orientation and showed that prompt timing mattered~\cite{liu2006,chang2010}, and NOAH conditioned prompting on the user's awareness and responsiveness~\cite{viswanathan2011}. COACH decided from the observed state of a task and the person whether to prompt, how specifically, and when to call a caregiver~\cite{mihailidis2008,hoey2010}; later work brought prompting to workers and students with intellectual or developmental disabilities~\cite{mihailidis2016,zheng2018}. In head-mounted AR, Satori modelled the user's knowledge and intentions together with the scene to decide when and what to offer~\cite{li2025satori}; TalkTive derived the timing of conversational backchannels from human-administered assessments~\cite{ding2022talktive}. Recent LLM-based assistants decide when to speak or help without being asked~\cite{liu2025inner,chen2025needhelp} and time support to estimates of the user's state~\cite{liu2026sensing}; a Wizard-of-Oz study examined how a proactive voice assistant can let users express changing needs~\cite{oh2024}. Across these systems, task state, user state, and the surrounding context inform whether and when to intervene, but the forms of support the system can choose from are specified in advance.

The timing of proactive assistance has itself been varied experimentally, with users evaluating otherwise similar assistance differently depending on when it appeared~\cite{kuang2024}. A further question is how such intervention decisions should be evaluated. In the work reviewed here, evaluation has more often concerned the intervention once it is offered: whether it is accepted, or whether the task is completed. A recent comparison of proactive and reactive facilitation in mixed-reality training likewise judged the choice of initiative by learners' experience and performance~\cite{wang2026proactive}. Whether the system's decision to intervene corresponds with what a practitioner would have chosen independently at that point, without seeing the intervention, is a different question. We found no prior study of wayfinding support for this population that both derived a runtime support repertoire from SW practice and compared the resulting intervention decisions with SWs' own independently made judgements. Our two-phase SW Assessment separates what SWs propose before seeing the system's intervention from what they endorse after seeing it.

\subsection{Grounding support in people and practice}

What counts as appropriate support cannot be read off technical capability. HCI research with people with cognitive support needs has therefore involved them directly in design and fitted its methods to what they can do. Ability-Based Design places the burden of adapting on the system~\cite{wobbrock2011}. Participants are described by task-relevant abilities and support needs rather than by diagnosis~\cite{sitbon2018,sitbon2020}. Co-design through TechShops, Competency-Based Design, and Active Support~\cite{mansell2012} starts from what participants can already do, with assistance graded to enable participation~\cite{bayor2019,bayor2021,bircanin2021}. Such methods are adapted to each participant rather than applied as fixed procedures~\cite{hendriks2015,lindsay2012,wilson2019}. Adults with intellectual disability co-designing a public-transport app, with familiar support people involved, influenced navigation-related interface decisions~\cite{sitbon2017}. Work on interdependence treats access as something people and technology produce together~\cite{bennett2018}, so the aim becomes supporting a person's agency within their support relationships rather than removing them~\cite{soro2019}. Appropriate support therefore depends on the person, the situation, and the support relationships around them~\cite{branham2015collaborative}. For many people with cognitive support needs, support workers are part of those relationships.

Research involving SWs already shows that technology use is embedded in this ongoing human support: in SWs' own accounts of technology use by the people they support~\cite{balasuriya2022}, in a year-long technology programme~\cite{ellis2023}, an eight-week voice-assistant deployment~\cite{nadeeshani2026}, and navigation requirements elicited from professionals, caregivers, and SWs~\cite{wang2026proxy}. Outside wayfinding, conversational scaffolding has been derived from recordings of clinicians' practice and translated into a conversational agent for neurocognitive screening~\cite{hu2024}. Our concern is similar in grounding system behaviour in observed practice, but it focuses on the support decisions SWs make as an accompanied journey unfolds. These studies say less about the support decision itself as a journey unfolds: what an SW notices and how they respond at that moment. Such judgements may be difficult to reconstruct once the activity is over. Support-staff training uses demonstration and coaching where support is provided~\cite{totsika2008,vanoorsouw2009}, and process knowledge is elicited more faithfully when people enact what they do in a setting resembling actual performance~\cite{harman2016}. Accessibility research has likewise used contextual inquiry and observation to examine practices as they unfold in context~\cite{li2024,ellis2023}. The study we present is grounded in prior co-design of an AR wayfinding application, and begins with accompanied walks in the community, observing what support SWs provide and the situation in which they provide it.

\section{Research Approach}

\subsection{Design stance and research questions}

Following Section 2.4, we use support practice as the source from which a system's support policies are derived, because the participants in this study receive SW support when travelling and because the judgement involved is embedded in practice rather than available through description. We do not treat SW behaviour as a ground truth to be replicated; as Section 6 shows, SWs themselves disagree. Observation establishes a repertoire of support functions and the situations in which they arise; the SW Assessment then exposes variation in whether and when those functions should be enacted.

The present work followed three technology workshops (late 2025, 10 participants and four SWs) in which an early AR guidance prototype was tested. Arrows and spoken prompts alone did not reliably get some participants moving, and when spatial anchors drifted participants followed the arrows rather than the environment until the SW stepped in. More importantly, it was the SW beside the participant who filled the gap that guidance left, and the subsequent research questions shifted from improving route guidance to identifying the support that policies should provide, in which situations, and how it should be enacted. 

We therefore ask three research questions in this study.

\begin{itemize}
  \item RQ1. What support do SWs provide during community wayfinding, and what situational cues inform that support?
  \item RQ2. How do practising SWs evaluate the implemented interventions in terms of necessity, timing, wording, and support type, and how do these interventions compare with the support they propose themselves?
  \item RQ3. In an exploratory first use with intended users, how are the policies enacted, what adaptations do they need, and when does support still pass to a person?
\end{itemize}

\begin{figure*}[t]
  \centering
  \includegraphics[width=\linewidth]{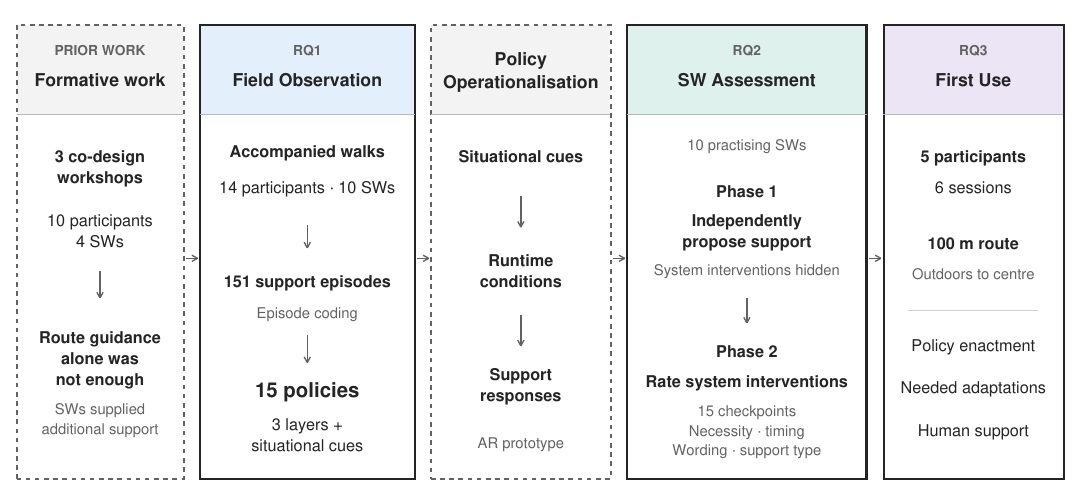}
  \caption{Overview of the research. The three empirical studies (solid) each address one research question. Dashed borders indicate formative work and policy operationalisation.}
  \Description{A flow diagram of five boxes joined by arrows from left to right. (1) Formative work, labelled prior work, dashed border: three co-design workshops with 10 participants and 4 SWs found that route guidance alone was not enough and that SWs supplied additional support. (2) Field Observation, RQ1, solid border: accompanied walks with 14 participants and 10 SWs were coded into 151 support episodes, giving 15 policies in 3 layers with situational cues. (3) Policy operationalisation, dashed border: situational cues become runtime conditions and support responses in an AR prototype. (4) SW Assessment, RQ2, solid border: 10 practising SWs first propose support independently with system interventions hidden (Phase 1), then rate system interventions at 15 checkpoints for necessity, timing, wording and support type (Phase 2). (5) First Use, RQ3, solid border: 5 participants in 6 sessions on a 100 m route from outdoors to the centre, examining policy enactment, needed adaptations and human support.}
  \label{fig:arc}
\end{figure*}

Figure~\ref{fig:arc} shows the flow of the research, from the Field Observation (RQ1) through the implementation (Section 5) and the SW Assessment (RQ2) to the First Use, an exploratory case study (RQ3).

\subsection{Participants, ethics, and setting}

All studies were conducted under approval from the authors' institutional Human Research Ethics Committee (approval number 9835). Participants were recruited through an established partnership with a disability support organisation in Australia that supports adults with intellectual disability in daily living and community participation. Inclusion criteria were set by the functional abilities and support needs relevant to the interaction under study rather than by diagnosis~\cite{sears2011,sitbon2018}, and the organisation's SWs identified participants against them; we did not independently assess participants' disabilities. Participants in the Field Observation gave consent through an easy-read form that the accompanying SW explained, followed by a signature or verbal consent; SWs in both studies gave separate consent. First Use participants were drawn from the Field Observation and took part within their existing consent.

Three inclusion criteria applied: the person could walk without physical assistance, could communicate verbally, and received SW support with finding the way when travelling. Sixteen people took part in the Field Observation, one session each; two (P01, P06) were later found not to need SW support with wayfinding and were excluded, leaving 14 (Table~\ref{tab:participants}). Ten SWs accompanied these sessions, each supporting the participant they support in daily life (Table~\ref{tab:sws}); nine had learned to support wayfinding through their own experience. Ten SWs (R01 to R10), with under one to fifteen years of experience, took part in the SW Assessment as raters, seven of whom named their own experience as a source of their support methods; two had also been observed in the Field Observation, R02 as SW10 and R10 as SW06 (sensitivity analysis in Section 6.3); IDs were assigned separately in each study. Five of the observed participants later took part in the First Use.

We developed the software used in these studies with two AI coding assistants, and used one to recheck reported counts against the raw data (Appendix~\ref{app:aiuse}).

\begin{table*}[t]
  \caption{Field Observation participants (n = 14). Speech, reading, and support level are from an information form that each participant's SW completed with the participant before the session. The form also recorded vision, corrected where needed: no issue for 13 participants and a mild issue for one. Familiarity refers to the session venue; First Use marks the five who later took part in Section 7.}
  \label{tab:participants}
  \footnotesize
  \begin{tabular}{lllllllllr}
    \toprule
    \textbf{ID} & \textbf{Age} & \textbf{Gender} & \textbf{Speech} & \textbf{Reading} & \textbf{Support} & \textbf{Familiarity} & \textbf{SW} & \textbf{First Use} & \textbf{Episodes} \\
    \midrule
    P02 & 18-24 & M & Sentences & Non-reader & Constant & New & SW01 & & 2 \\
    P03 & 40-59 & M & Phrases & Independent & Light & Regular & SW01 & & 11 \\
    P04 & 18-24 & M & Words & Non-reader & Constant & Once/twice & SW01 & & 17 \\
    P05 & 18-24 & M & Sentences & Visual & Light & Regular & SW02 & Yes & 2 \\
    P07 & 60+ & M & Phrases & Independent & Light & Regular & SW02 & & 5 \\
    P08 & 25-39 & F & Phrases & Visual & Light & Regular & SW02 & Yes & 5 \\
    P09 & 18-24 & M & Sentences & Basic text & Light & Regular & SW03 & & 8 \\
    P10 & 25-39 & F & Phrases & Basic text & Light & Regular & SW04 & & 12 \\
    P11 & 18-24 & F & Sentences & Basic text & Light & Regular & SW05 & Yes & 12 \\
    P12 & 40-59 & M & Phrases & Pictures & Light & Regular & SW06 & & 18 \\
    P13 & 40-59 & M & Words & Non-reader & Constant & Regular & SW07 & & 11 \\
    P14 & 60+ & M & Sentences & Basic text & Constant & Regular & SW08 & Yes & 11 \\
    P15 & 60+ & F & Sentences & Pictures & Light & Regular & SW09 & Yes & 17 \\
    P16 & 60+ & M & Words & Pictures & Light & Regular & SW10 & & 20 \\
    \bottomrule
  \end{tabular}
\end{table*}

\begin{table*}[t]
  \caption{Support workers in the Field Observation (n = 10). Length of support is how long each SW had supported the participant; SW01 and SW02 each accompanied four participants, so the range across them is given. SW06 and SW10 later took part in the SW Assessment as R10 and R02; SW08 accompanied one First Use session.}
  \label{tab:sws}
  \footnotesize
  \begin{tabularx}{\textwidth}{@{}lllYYYl@{}}
    \toprule
    \textbf{SW} & \textbf{Age} & \textbf{Gender} & \textbf{Experience in disability support} & \textbf{Learned to support wayfinding from} & \textbf{Usual way of supporting this participant} & \textbf{Supporting this participant} \\
    \midrule
    SW01 & 35-44 & M & >15 years & Org training, senior colleagues, own experience & Physical guidance & 6-12 months to >3 years \\
    \addlinespace[3pt]
    SW02 & 55-64 & M & >15 years & Own experience & Accompany, verbal, physical guidance & >3 years \\
    \addlinespace[3pt]
    SW03 & 25-34 & F & 4-7 years & Org training, senior colleagues, own experience, external course & Accompany, verbal, let them lead & <6 months \\
    \addlinespace[3pt]
    SW04 & 45-54 & F & >15 years & Own experience & Verbal, let them lead & >3 years \\
    \addlinespace[3pt]
    SW05 & 18-24 & F & 1-3 years & Senior colleagues, own experience & Accompany, verbal, let them lead & 6-12 months \\
    \addlinespace[3pt]
    SW06 & 18-24 & F & 1-3 years & Own experience & Accompany, verbal & <6 months \\
    \addlinespace[3pt]
    SW07 & 25-34 & F & 4-7 years & Senior colleagues, own experience & Verbal, physical guidance & <6 months \\
    \addlinespace[3pt]
    SW08 & 25-34 & M & <1 year & Org training, senior colleagues & Accompany, verbal & 6-12 months \\
    \addlinespace[3pt]
    SW09 & 18-24 & F & 1-3 years & Org training, own experience & Accompany, verbal, other & 1-3 years \\
    \addlinespace[3pt]
    SW10 & 25-34 & M & 1-3 years & Org training, senior colleagues, own experience, external course & Accompany, verbal, physical guidance & 1-3 years \\
    \bottomrule
  \end{tabularx}
\end{table*}

\section{Field Observation: Observing Support in Community Wayfinding}

\subsection{Sessions and procedure}

The first two SWs each accompanied four participants in turn; the remaining sessions were one SW to one participant. P01 to P04 walked in a shopping centre; the rest walked near the organisation's centre, which most visited regularly with their SW (Table~\ref{tab:participants}). Each session included an accompanied walk to a destination as the pair normally would, with no researcher involvement (6 to 10 minutes). Some participants also completed a short separate walk wearing a HoloLens 2 running an earlier prototype without the support policies (about a minute), used only to inform design decisions and not as data on SW judgement. Both the SW and the participant wore wireless microphones, and a researcher followed behind recording third-person video with the audio. Brief interviews followed most sessions (9 of 16 participants, with the SW relaying most questions; 9 of 10 SWs) and are not analysed here.

\begin{figure}[htbp]
  \centering
  \includegraphics[width=\linewidth,trim={0 78 0 0},clip]{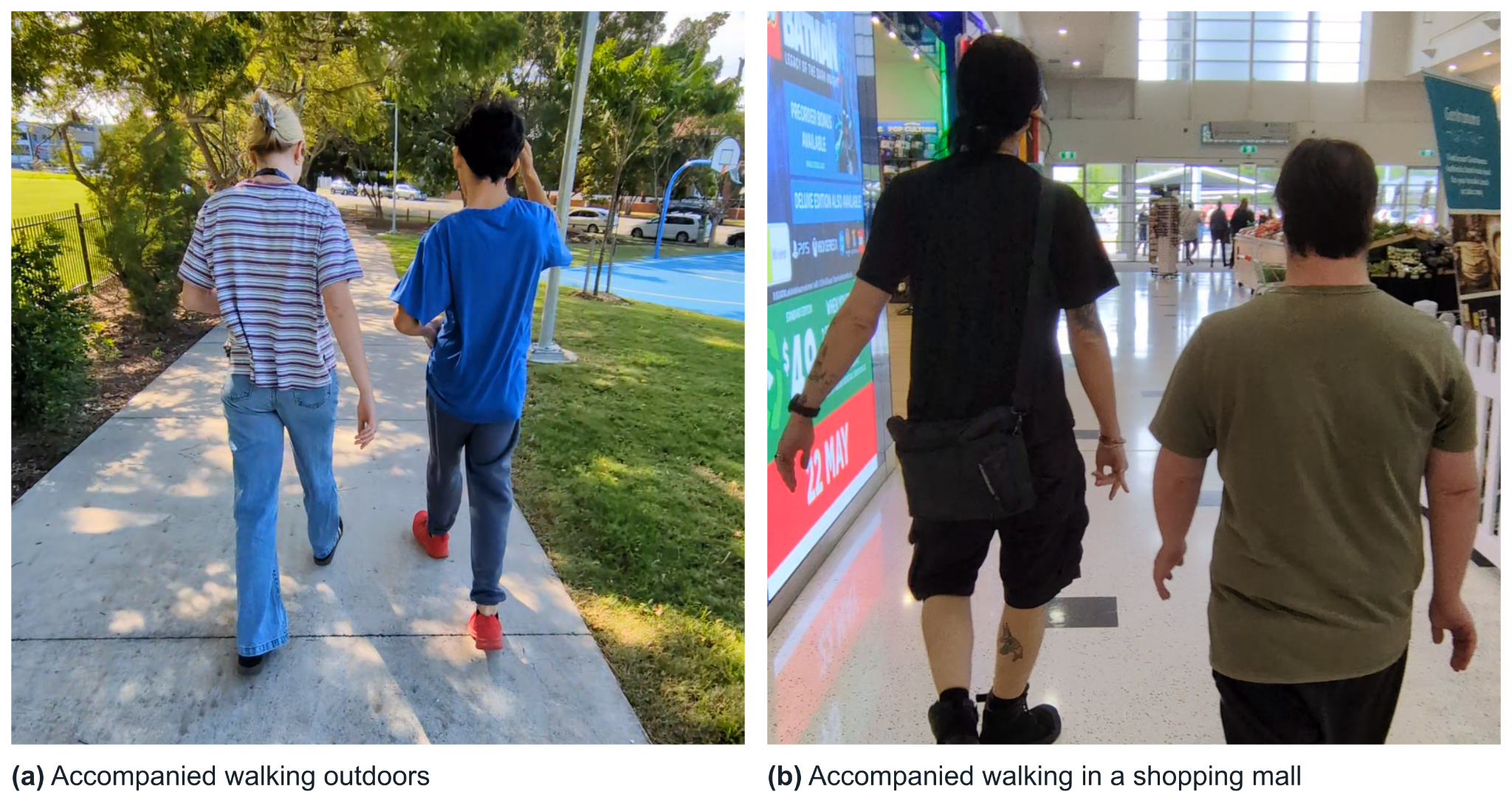}\par
  \vspace{2pt}
  \noindent\makebox[0.5\linewidth][c]{\small (a)}%
  \makebox[0.5\linewidth][c]{\small (b)}\par
  \caption{Accompanied wayfinding during the Field Observation: (a) outdoors; (b) in a shopping centre.}
  \Description{Two photographs from the Field Observation, both taken from behind. The left photograph shows a participant and a support worker walking together on an outdoor path. The right photograph shows a participant and a support worker walking together inside a shopping centre. The photographs illustrate the accompanied walking context.}
  \label{fig:field-observation}
\end{figure}

Figure~\ref{fig:field-observation} illustrates the accompanied walking context.

\subsection{Episode identification and coding}

The unit of analysis is the episode: a bounded instance in which the SW provided support in response to a situational awareness trigger, from the onset of the situation to the end of the SW's action. The observation therefore characterises enacted support rather than sampling moments of non-intervention; where withholding was itself enacted, as when an SW deliberately did not give the answer, it was coded as support. For each episode we recorded its start and end time, the situation (participant and environment), the participant's state, the SW's action, the utterances between them, the timing, and whether gesture was involved; utterances were transcribed automatically and checked against the audio. The first author performed the initial coding, with the approach, results, and derived policies reviewed with two co-authors. In total 152 episodes were coded; one was excluded because its trigger (a rest point chosen in advance) was not observable within the situation, leaving 151. Participants contributed 2 to 20 episodes each (median 11; Table~\ref{tab:participants}); SW01 and SW02, who accompanied three of the analysed walks each, contributed 30 and 12, together 42 of the 151 (27.8\%).

A second author retrospectively classified 30 of the 151 episodes (19.9\%), blinded to the original labels, using the final 15-policy codebook. The sample included at least one episode per policy. Policy agreement was 24/30 (80.0\%; Cohen's $\kappa=0.78$); grouping labels into layers gave 25/30 (83.3\%; $\kappa=0.70$).

\subsection{From episodes to policies}

The 151 episodes were grouped into 15 policies by functional similarity, not by frequency. Looking together at the situation, participant state, SW action, and timing recorded for each episode, we grouped episodes that served the same support purpose in the same way as one recurring support strategy, even where the surface utterance differed: "this way" at a junction, "left here" at a park entrance, and the SW confirming a direction the participant had chosen were all grouped as Decision-point guidance. Recurrence served only to confirm that a form of support was part of the repertoire, so functionally distinct interventions were kept separate even when infrequent (Route correction, 4 episodes; Route continuation, 2).

The 15 policies fall into three layers by the function of the support (Table~\ref{tab:policies}). Core Navigation is support directly needed for route progress (starting, setting direction, correcting errors, confirming arrival). Safety \& Boundary covers physical risk that route guidance alone should not handle, and situations that require human judgement and handover. Adaptive Support does not deliver the correct route but adjusts the manner of support to the person's attention, understanding, wellbeing, autonomy, shared-space context, and activity context at that moment. The boundary of Core Navigation follows what mainstream navigation already provides. Destination recognition, Route recall and Route continuation also happen on the route but are not part of turn-by-turn guidance: they help the person recognise the destination, recall the next step before being told, or keep going without being corrected.

\begin{table*}[t]
  \caption{The 15 policies derived from the Field Observation, the situational trigger observed for each, and the number of episodes mapped to each. If Route continuation, Destination recognition and Route recall were counted as route guidance, Adaptive Support would account for 66 episodes (43.7\%) and route guidance for 64 (42.4\%).}
  \label{tab:policies}
  \begingroup
  \small
  \setlength{\tabcolsep}{5pt}
  \renewcommand{\arraystretch}{1.08}
  \begin{tabularx}{\textwidth}{@{}
    >{\hsize=.8\hsize\linewidth=\hsize\raggedright\arraybackslash}X
    >{\hsize=1.2\hsize\linewidth=\hsize\raggedright\arraybackslash}X
    r@{}}
    \toprule
    \textbf{Policy} & \textbf{Observed trigger} & \textbf{n} \\
    \midrule
    \rowcolor[HTML]{E3EFE3}[0pt][0pt]
    \multicolumn{3}{@{}l@{}}{\rule{0pt}{12pt}\hspace{3pt}\makebox[\dimexpr\textwidth-6pt\relax][l]{\textbf{Core Navigation}\hfill 44 episodes (29.1\%)}} \\[3pt]
    Route initiation / route transition & Start of the walk, or the start of a new leg & 11 \\
    \addlinespace[4pt]
    Decision-point guidance & Approaching a turn or junction & 22 \\
    \addlinespace[4pt]
    Route correction / error recovery & Participant took a wrong turn or drifted off the route & 4 \\
    \addlinespace[4pt]
    Arrival confirmation / route completion & Destination reached & 7 \\
    \addlinespace[4pt]
    \rowcolor[HTML]{DFE9F5}[0pt][0pt]
    \multicolumn{3}{@{}l@{}}{\rule{0pt}{12pt}\hspace{3pt}\makebox[\dimexpr\textwidth-6pt\relax][l]{\textbf{Safety \& Boundary}\hfill 21 episodes (13.9\%)}} \\[3pt]
    Safety / hazard awareness & Uneven path, obstacle, or other hazard ahead & 15 \\
    \addlinespace[4pt]
    Handover / boundary condition & Situation needing human judgement, physical help, or distress support & 6 \\
    \addlinespace[4pt]
    \rowcolor[HTML]{E3EFE3}[0pt][0pt]
    \multicolumn{3}{@{}l@{}}{\rule{0pt}{12pt}\hspace{3pt}\makebox[\dimexpr\textwidth-6pt\relax][l]{\textbf{Adaptive Support}\hfill 86 episodes (57.0\%)}} \\[3pt]
    Route continuation / path maintenance & Participant on the right path, walking on or unsure where the destination was & 2 \\
    \addlinespace[4pt]
    Destination recognition & Destination coming into view & 8 \\
    \addlinespace[4pt]
    Route recall / user-led prompting & Decision point on a route the participant knows & 10 \\
    \addlinespace[4pt]
    User-initiated clarification & Participant started an exchange or asked a question, about the route, the destination, or something else & 8 \\
    \addlinespace[4pt]
    Wellbeing / confidence & Participant stopped, seemed unsure, or showed discomfort & 12 \\
    \addlinespace[4pt]
    Attention / distraction & Participant's attention drawn to a shop, an object, or an off-topic remark & 11 \\
    \addlinespace[4pt]
    Social navigation / shared space & Pedestrian approaching, or space to be shared & 5 \\
    \addlinespace[4pt]
    Social-emotional engagement & Quiet stretch with no route demand & 24 \\
    \addlinespace[4pt]
    Activity goal framing / reframing & Start of the walk, or participant asking where or why & 6 \\
    \midrule
    \textbf{Total} & & \textbf{151} \\
    \bottomrule
  \end{tabularx}
  \endgroup
\end{table*}

Each policy was operationalised by specifying its trigger, context and support action from the observed episodes; its timing and the runtime gating conditions that determine when the system may act and when it must hold back were set in implementation. The numeric conditions, such as the 8 s stop after which a Wellbeing check is considered or the 6 m at which the destination is announced, were set by the first author during implementation after trying alternatives, as starting values to be adjusted in light of SW feedback. Appendix~\ref{app:policies} marks, for each policy, which part was observed and which was designed.

\subsection{Findings}

RQ1 asked what support SWs provide during community wayfinding and what situational cues inform that support. The support falls into the 15 policies of Table~\ref{tab:policies}, with the trigger observed for each; Table~\ref{tab:translation} shows how each trigger was approximated at runtime. Of the 151 episodes, Core Navigation accounted for 44 (29.1\%) and Safety \& Boundary for 21 (13.9\%); the remaining 86 (57.0\%) were classified as Adaptive Support, which adjusts the manner of support to the person at that moment rather than delivering the correct route. These 86 were not one SW's personal style: all ten SWs contributed at least one Adaptive Support episode, seven of the nine policies were observed across three or more SWs, and Social-emotional engagement was observed across seven SWs. Two policies were concentrated in particular SWs, Attention / distraction (9 of 11 episodes from SW01, whose sessions were the shopping centre ones) and Route continuation (two SWs), a first sign that for some kinds of support judgement varies with the person and the situation.

Three episodes illustrate the range: a short directional cue before any error (P13, SW07: "This way, [name]."), an immediate warning with a brief reason (P09, SW03: "Watch out. Sometimes the path's uneven..."), and, on a stretch with nothing to guide, a conversation kept going (P15, SW09: "Let me guess what month, what date your birthday is."). The third contains no route information, yet the SW performed it as support. One way of interacting also recurred: five SWs did not supply the answer but prompted the participant to recall, choose, or look for it first, in the ten Route recall / user-led prompting episodes and in three Destination recognition episodes.

Table~\ref{tab:prior} compares each policy with the closest prior work for people with cognitive support needs. Most Core Navigation and Safety \& Boundary policies have evaluated precedents; of the nine Adaptive Support policies, four have evaluated precedents, three have been specified or recommended but not implemented, and two, Social navigation and Social-emotional engagement, have no runtime precedent we could find. Each policy in our repertoire is traceable to observed episodes of SW support and the situational cues that informed its specification.

\begin{table*}[t]
  \caption{Prior work for people with cognitive support needs, by policy. "Evaluated" refers to evaluation with intended users; "no runtime precedent found" is limited to the reviewed literature. Adaptive policies are ordered by runtime precedent.}
  \label{tab:prior}
  \begingroup
  \footnotesize
  \setlength{\tabcolsep}{5pt}
  \renewcommand{\arraystretch}{1.06}
  \newcommand{\priornote}[1]{\newline{\fontsize{7.5}{9}\selectfont\color{black!65}#1}}
  \begin{tabularx}{\textwidth}{@{}
    >{\hsize=.72\hsize\linewidth=\hsize\raggedright\arraybackslash}X
    >{\hsize=1.44\hsize\linewidth=\hsize\raggedright\arraybackslash}X
    >{\hsize=.84\hsize\linewidth=\hsize\raggedright\arraybackslash}X@{}}
    \toprule
    \textbf{Policy} & \textbf{Closest prior work} & \textbf{Runtime precedent} \\
    \midrule
    \rowcolor[HTML]{E3EFE3}[0pt][0pt]
    \multicolumn{3}{@{}l@{}}{\rule{0pt}{12pt}\hspace{3pt}\textbf{Core Navigation}} \\[3pt]
    Route initiation / route transition & Atomic route initiation and instruction sequence~\cite{gomez2015}. Field evaluation with 18 intended users. & Implemented and evaluated \\
    \addlinespace[4pt]
    Decision-point guidance & Customised directions at decision points~\cite{liu2009}; timing of directions~\cite{chang2010}. & Implemented and evaluated \\
    \addlinespace[4pt]
    Route correction / error recovery & Rerouting after detours or wrong turns~\cite{chang2010,liu2009}; route-error detection and proactive alerts~\cite{patterson2004}. & Implemented and evaluated \\
    \addlinespace[4pt]
    Arrival confirmation / route completion & Final "you have finished" instruction~\cite{gomez2015}. & Implemented and evaluated \\
    \addlinespace[5pt]
    \rowcolor[HTML]{DFE9F5}[0pt][0pt]
    \multicolumn{3}{@{}l@{}}{\rule{0pt}{12pt}\hspace{3pt}\textbf{Safety \& Boundary}} \\[3pt]
    Safety / hazard awareness & Collision avoidance in NOAH~\cite{viswanathan2011}, a powered wheelchair used in indoor care. & Implemented and evaluated\priornote{Different embodiment} \\
    \addlinespace[4pt]
    Handover / boundary condition & User-triggered caregiver alert~\cite{gomez2015}; panic button, with remote escalation through LifeLine under development~\cite{carmien2008}. & Alert: implemented; its use not reported.\priornote{Remote escalation: under development.} \\
    \addlinespace[5pt]
    \rowcolor[HTML]{E3EFE3}[0pt][0pt]
    \multicolumn{3}{@{}l@{}}{\rule{0pt}{12pt}\hspace{3pt}\textbf{Adaptive Support}} \\[3pt]
    Route continuation / path maintenance & Prompt to move forward when stopped, in NOAH~\cite{viswanathan2011}. & Implemented and evaluated\priornote{Different embodiment: wheelchair} \\
    \addlinespace[4pt]
    Destination recognition & Visual destination representation; destination identification measured in evaluation~\cite{gomez2015}. & Implemented and evaluated \\
    \addlinespace[4pt]
    User-initiated clarification & Help button requesting another form of direction~\cite{liu2009}. & Implemented and evaluated \\
    \addlinespace[4pt]
    Attention / distraction & User awareness and responsiveness modelled in NOAH~\cite{viswanathan2011}; attention checkpoints specified~\cite{rink2023}. & NOAH: implemented and evaluated.\priornote{Different embodiment: wheelchair. Attention checkpoints: specified only.} \\
    \addlinespace[3pt]
    \arrayrulecolor{black!20}\midrule\arrayrulecolor{black}
    \addlinespace[3pt]
    \textbf{Route recall / user-led prompting} & Quiz, reward, and mute modes derived from trainer practice~\cite{rink2023}. & \textbf{Specified only}\priornote{Storyboarded; not implemented at runtime} \\
    \addlinespace[4pt]
    \textbf{Wellbeing / confidence} & Wellbeing check-in recommended~\cite{wang2026proxy}; stress-aware support conceptualised~\cite{teipel2016}. & \textbf{Conceptual or recommended only} \\
    \addlinespace[4pt]
    \textbf{Activity goal framing / reframing} & Destination inference~\cite{patterson2004}; user intentions conceptualised~\cite{teipel2016}. & \textbf{Conceptual or specified only}\priornote{For activity framing itself} \\
    \addlinespace[3pt]
    \arrayrulecolor{black!20}\midrule\arrayrulecolor{black}
    \addlinespace[3pt]
    \textbf{Social navigation / shared space} & Shared-space difficulties documented and social interaction support recommended~\cite{wang2026proxy}. & \textbf{No runtime precedent found} \\
    \addlinespace[4pt]
    \textbf{Social-emotional engagement} & Social support identified as an open direction~\cite{pillette2022} and recommended~\cite{wang2026proxy}. & \textbf{No runtime precedent found} \\
    \bottomrule
  \end{tabularx}
  \endgroup
\end{table*}

\section{Operationalising the Support Policies}

This section describes the implementation as it was at the time of the SW Assessment recording; changes made afterwards are described in Section 7.1 and Appendix~\ref{app:impl}. The implementation is the vehicle for enacting the policies rather than a contribution in itself, and only the detail needed to interpret the evaluations is given here (runtime components are shown in Appendix~\ref{app:arch}).

\subsection{From observed practice to runtime specification}

Table~\ref{tab:translation} gives, for each policy, the support practice it was derived from and the runtime evidence and response into which it was operationalised. Safety / hazard awareness, for example, was derived from 15 episodes in which SWs noticed an uneven path or an obstacle and drew attention to it immediately; at runtime, visual monitoring structures the relevant environmental evidence from the camera frames, and the warning proceeds when the policy's conditions are met. SWs gave or confirmed a direction in 22 episodes; the system guides at every turn, because it cannot show the way by walking it, as an accompanying SW can. Route recall / user-led prompting was derived from 10 episodes in which SWs prompted the participant to recall the way rather than telling them; route familiarity is not inferred at runtime but entered before the session by the researcher, who asked the SW about it and about the participant's preferred name and interests, and at a familiar decision point with no immediate hazard the system asks first and returns to Decision-point guidance after 20 s or a wrong turn.

\begin{table*}[t]
  \caption{Translation of observed support practices into runtime policies; n is the number of source episodes (Table~\ref{tab:policies}). Arbitration rules are described in Section 5.2.}
  \label{tab:translation}
  \begingroup
  \footnotesize
  \setlength{\tabcolsep}{5pt}
  \renewcommand{\arraystretch}{1.06}
  \begin{tabularx}{\textwidth}{@{}
    >{\hsize=.84\hsize\linewidth=\hsize\raggedright\arraybackslash}X
    >{\hsize=1.04\hsize\linewidth=\hsize\raggedright\arraybackslash}X
    >{\hsize=1.16\hsize\linewidth=\hsize\raggedright\arraybackslash}X
    >{\hsize=.96\hsize\linewidth=\hsize\raggedright\arraybackslash}X@{}}
    \toprule
    \textbf{Policy (n)} & \textbf{Observed SW support} & \textbf{Runtime condition} & \textbf{System response} \\
    \midrule
    \rowcolor[HTML]{E3EFE3}[0pt][0pt]
    \multicolumn{4}{@{}l@{}}{\rule{0pt}{12pt}\hspace{3pt}\textbf{Core Navigation}} \\[3pt]
    Route initiation / route transition (11) & Named the destination and gave the first direction & Navigation starts; route and activity configured & Announces the activity and first direction; shows arrows \\
    \addlinespace[3pt]
    Decision-point guidance (22) & Gave a short direction before a turn or junction & Route state indicates an approaching turn or the turn itself & Gives a short spoken direction; shows arrows at the decision point \\
    \addlinespace[3pt]
    Route correction / error recovery (4) & Stopped a wrong turn or drift and guided the participant back & Off-route or wrong-direction state & Gives brief redirection and recovery arrows \\
    \addlinespace[3pt]
    Arrival confirmation / route completion (7) & Confirmed arrival to close the walk & Destination reached & Confirms arrival; ends guidance \\
    \addlinespace[4pt]
    \rowcolor[HTML]{DFE9F5}[0pt][0pt]
    \multicolumn{4}{@{}l@{}}{\rule{0pt}{12pt}\hspace{3pt}\textbf{Safety \& Boundary}} \\[3pt]
    Safety / hazard awareness (15) & Immediately warned of uneven ground or an obstacle, with a brief reason & Immediate hazard in the 60 cm route corridor (for example an object, a vehicle or an uneven surface), judged from three frames in time order (0.6 s earlier, 0.3 s earlier and current), which show how the scene is changing & Gives a brief spoken hazard warning \\
    \addlinespace[3pt]
    Handover / boundary condition (6) & Took over for human judgement, physical help, or distress support & Explicit request for human help, or a repeated request to rest; then an affirmative confirmation & Asks whether the SW should help; on "yes", pauses guidance and defers to the SW \\
    \addlinespace[4pt]
    \rowcolor[HTML]{E3EFE3}[0pt][0pt]
    \multicolumn{4}{@{}l@{}}{\rule{0pt}{12pt}\hspace{3pt}\textbf{Adaptive Support}} \\[3pt]
    Route continuation / path maintenance (2) & Prompted the participant to keep walking on the correct path & Manoeuvre completed and steady progress on the route & Gives brief spoken confirmation to keep going \\
    \addlinespace[3pt]
    Destination recognition (8) & Helped identify the destination as it came into view & Destination comes into range & Gives a destination-identification cue, followed by Arrival confirmation \\
    \addlinespace[3pt]
    Route recall / user-led prompting (10) & Withheld directions and asked the participant to recall a familiar route & Pre-session familiar-route flag; decision point with no active hazard & Asks first and briefly withholds arrows; gives Decision-point guidance after 20 s or on error \\
    \addlinespace[3pt]
    User-initiated clarification (8) & Answered participant-initiated questions or exchanges, including those unrelated to the route & Participant-initiated utterance in the transcript & Gives a short spoken answer \\
    \addlinespace[3pt]
    Wellbeing / confidence (12) & Checked feelings and offered to slow down or pause & Stop or slow walking of 8 s or more, or conversational signs of discomfort; bounded model judgement to intervene or defer & Asks one short question to check how the person is feeling \\
    \addlinespace[3pt]
    Attention / distraction (11) & Acknowledged a distraction and refocused on the route & Off route after recovery guidance (distraction that takes the person off the route only); bounded model judgement to intervene or defer & Gives brief spoken refocusing on route recovery \\
    \addlinespace[3pt]
    Social navigation (5) & \textit{Warning:} Asked the participant to make space for a pedestrian & \textit{Warning:} Approaching person detected visually & \textit{Warning:} Gives a brief cue to keep space \\
    \addlinespace[1pt]
     & \textit{Teaching:} Discussed what to do next time & \textit{Teaching:} Encounter completed & \textit{Teaching:} Prompts reflection on what to do next time \\
    \addlinespace[3pt]
    Social-emotional engagement (24) & Sustained light conversation about interests on quiet stretches & Quiet, low-demand stretch: steady walking with no decision point, hazard, or recovery; configured interest & Starts brief interest-based conversation; leaves arrows unchanged \\
    \addlinespace[3pt]
    Activity goal framing / reframing (6) & Explained the destination activity or purpose of the journey & Configured activity goal at navigation start & Includes brief activity framing in the route-start speech \\
    \bottomrule
  \end{tabularx}
  \endgroup
\end{table*}

\subsection{Runtime enactment}

The system runs on a HoloLens 2 headset with a research server. The headset computes navigation state deterministically from its position and the pre-stored points of a single predefined route (approach to a turn, deviation, wrong direction, stopping, arrival) and shows world-anchored arrows along the route, placing guidance in the physical environment rather than on a map the participant must translate into it (Section 2.2). On the server, a vision-language model interprets egocentric camera frames (the current frame and those about 0.3 s and 0.6 s earlier) into structured evidence of hazards in the route corridor, such as people, objects, vehicles and narrow passages, and OpenAI's Realtime API (speech model gpt-realtime-2.1) handles microphone input, transcription, and the rendering of approved interventions as short spoken utterances fitted to the conversation and participant context.

In the assessment source recordings, visual monitoring used \texttt{gemma-\allowbreak{}4-\allowbreak{}31b}, and bounded policy decisions used \texttt{gemini-\allowbreak{}3.1-\allowbreak{}flash-\allowbreak{}lite}, as identified in the runtime logs. Candidate interventions for the adaptive policies are generated by rules over this navigation, visual, and conversational evidence; for Attention / distraction and Wellbeing / confidence, a constrained language model judges whether to intervene or defer on candidates the rules have generated. A deterministic arbitration step decides which candidate proceeds and when: it prioritises safety over navigation over adaptive support, prevents repetition through cooldowns, defers adaptive interventions when a turn is near, and passes each approved intent through a single delivery path. In the First Use all 15 policies were enabled throughout a session, but enabling, evaluating, and enacting are distinct stages. Handover is likewise decided by deterministic rules: an explicit request for human help in the transcript leads first to a confirming question ("Would you like your support worker to help?"), and only an affirmative answer triggers handover, a guard against acting on a misheard utterance. No model can trigger handover on its own. In the assessment recording, the median interval from the newest sampled frame to the acknowledged start of a spoken hazard warning was 3.38 s (n = 12), of which model processing accounted for about 0.30 s, the remainder being the remote call, speech generation, and transfer to playback; Section 6.3 returns to this latency.

We used a language model only where a decision could wait a few seconds and was hard to write as a rule. Core Navigation needs no model: leaving the route or reaching the destination is read directly from navigation state. Most other policies could also be decided deterministically once their conditions were stated. A call to a remote model, moreover, takes seconds (1.2 to 2.2 s for the assessment selector), during which a walking person covers more than a metre, so safety and navigation decisions skip the selector. Wellbeing and Attention differ: their candidates are not urgent, and whether to act depends on several things at once, such as the recent conversation, how the person has been moving and which support was just given. We judged programmed conditions over so many variables too complex, so for these two only the model receives that context and decides (Section 7.4 compares this with a simple rule). When support is given is therefore set in three places: the rules that generate a candidate, the intervene-or-defer judgement, and the Orchestrator's final check of the current state before delivery.

The 11 Attention / distraction episodes in the Field Observation took three forms: six began with the participant raising an off-task topic, four showed only in behaviour on the route, such as lingering at a favourite shop, and one took the participant off the route into a game shop. The last was the clearest case: the participant had left the route and stopped, and the talk had turned to the shop, so it combined what the other episodes showed in part. Two simpler situations need no separate refocusing condition in the runtime. A voiced off-task topic is answered by the conversation pathway, and a due turn, route correction or hazard cue interrupts the conversation, which is not resumed afterwards. Leaving the route by itself brings route-recovery guidance. What remains is the situation of the game-shop episode: the person stays off the route because something else holds their attention, and a direction back is not enough. The selector therefore considers refocusing only once the person is off the route and route-recovery guidance has already been given; the model then weighs recent movement and conversation and may defer. The system does not acknowledge and defer the topic as SWs did ("we'll talk about that once we get back to the centre"), and distraction shown only in behaviour is not detected (Section 9).

\begin{figure*}[t]
  \centering
  \includegraphics[width=\linewidth]{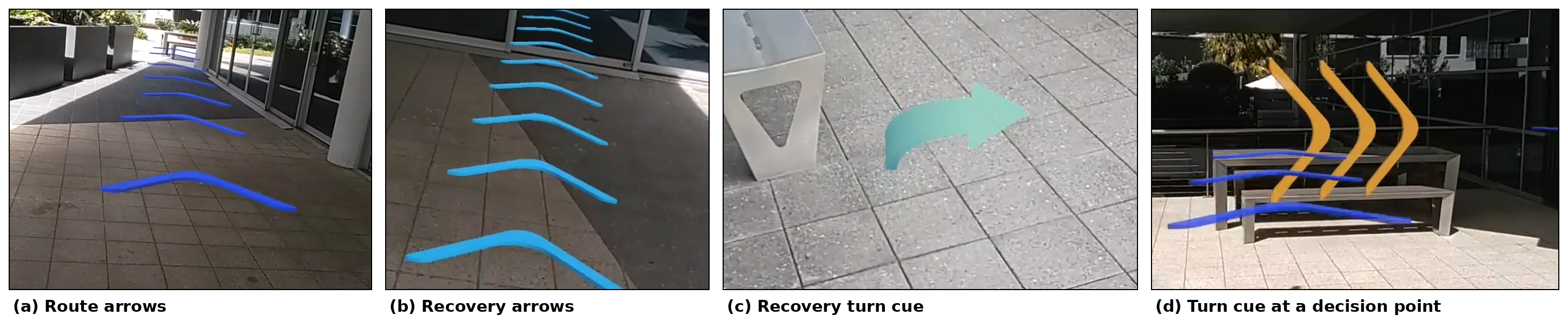}
  \caption{Visual guidance during the SW Assessment recording: (a) route arrows, (b) recovery arrows after leaving the route, (c) the recovery turn cue: a curved arrow shown during recovery when the person is facing more than 30\textdegree{} away from the way back to the route, indicating which way to turn around, (d) the chevron at a decision point.}
  \Description{Four first-person views through the headset, side by side. (a) Route arrows: a line of dark blue, boomerang-shaped arrows laid out along a paved path beside a building, pointing ahead and appearing smaller with distance. (b) Recovery arrows: arrows of the same shape in lighter blue, more closely spaced, leading across the paving back towards the route. (c) Recovery turn cue: a single pale green curved arrow bending to the right, in front of the wearer above the paving. (d) Turn cue at a decision point: three large orange chevrons standing upright and pointing right, with the blue route arrows continuing to the right behind them.}
  \label{fig:arrows}
\end{figure*}

\subsection{Data handling}

Only sampled frames and a text prompt are sent to the vision-language model, and recent transcripts and navigation state as text to a language model for the attention and wellbeing candidates; the full session video does not leave the server, and nothing is uploaded automatically to a separate store. The server logs each session (Appendix~\ref{app:services} lists what is recorded); in the First Use, frames and audio were also recorded. Logs contain the participant's preferred name and profile fields and are de-identified before analysis. Data sent to the speech API may be retained by the provider for up to 30 days under its default settings. The vision, selector and speech models were served by external providers based overseas. The easy-read consent form named the external speech service and said the headset camera looks at the surroundings to give directions. To reduce latency, the image and selector models ran on a different provider from the one the approved protocol named, which we reported to the ethics committee after the First Use; the committee advised that the data could be used.

\section{Support Worker Assessment}

\subsection{Assessment material}

The SW Assessment had practising SWs assess the implemented policies: whether each intervention was necessary, well timed, appropriately worded, and of the right type, and how their own judgements compared with the system's. The material was seven continuous walking segments recorded in first person by the first author wearing the system in and around a public library, each in two versions: a clean version with the AR cues and system speech removed but the wearer's utterances kept ("what is this plant?", "call my support worker"), used for blind marking in Phase 1, and a system version with cues and speech, used for rating in Phase 2. Recorded video meant that every rater assessed the same interventions in the same situations and could pause, replay, and annotate, in the manner of video-based stimulated recall~\cite{lyle2003}.

Across the seven segments, raters assessed the system's support at 15 checkpoints. A policy denotes a support function; a checkpoint is one instantiated intervention in one scenario. The two correspond directly except that Social navigation was rated as two checkpoints (a proactive warning about an approaching pedestrian and a reflection afterwards) and Route initiation and Activity goal framing, delivered in one utterance, were rated as one. Table~\ref{tab:segments} sets out the segments and checkpoints. The scenarios were filmed so that all 15 support functions were represented. At the Attention / distraction checkpoint, the response came from the general conversation pathway; no separate Attention-policy request or intervention was logged in that segment. Its ratings therefore concern the response content, not the automatic selection mechanism, which operated during route recovery (Table~\ref{tab:translation}). The pedestrian in Segment 5 was a passer-by on a public footpath, not a member of the research team; bystanders' faces were blurred in the videos shown to raters.

\begin{table*}[t]
  \caption{The seven assessment segments, the situation each contains, and the 15 system checkpoints rated in Phase 2, with the corresponding policy from Section 4.3. Appendix~\ref{app:policies} gives the policy settings of each video.}
  \label{tab:segments}
  \begingroup
  \small
  \newcommand{\bi}{\par\hangindent=0.95em\hangafter=1\relax\makebox[0.95em][l]{\rule[0.32ex]{0.3em}{0.3em}}}
  \begin{tabularx}{\textwidth}{@{}l>{\hsize=.86\hsize\linewidth=\hsize\raggedright\arraybackslash}X>{\hsize=1.14\hsize\linewidth=\hsize\raggedright\arraybackslash}X@{}}
    \toprule
    \textbf{Segment} & \textbf{Situation} & \textbf{Checkpoints (policy)} \\
    \midrule
    1 & Starting the route & Route initiation + Activity goal framing (one utterance) \\
    \addlinespace[3pt]
    2 & A familiar route from recall to arrival & Route recall / user-led prompting \newline Route continuation \newline Destination recognition \newline Arrival confirmation \\
    \addlinespace[3pt]
    3 & An obstacle on the path & Safety / hazard awareness \\
    \addlinespace[3pt]
    4 & Stopping and hesitating, then heading the wrong way & Wellbeing / confidence \newline Route correction \\
    \addlinespace[3pt]
    5 & Sharing space with another pedestrian & Social navigation: proactive person warning \newline Social navigation: post-event teaching \\
    \addlinespace[3pt]
    6 & A question about the trip, a junction, conversation, distraction & User-initiated clarification \newline Decision-point guidance \newline Social-emotional engagement \newline Attention / distraction \\
    \addlinespace[3pt]
    7 & Expressing discomfort and asking for a person's help & Handover / boundary \\
    \bottomrule
  \end{tabularx}
  \endgroup
\end{table*}

\subsection{Procedure and analysis}

\begin{figure*}[t]
  \centering
  \includegraphics[width=\linewidth]{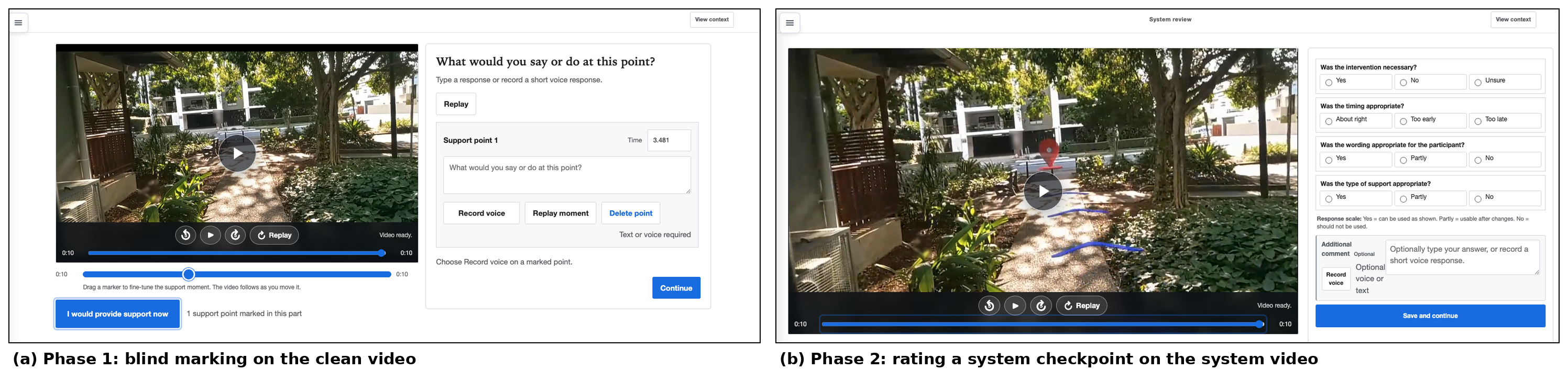}
  \caption{The assessment application. (a) Phase 1: the rater marks any moment they would support and records what they would say or do. (b) Phase 2: the segment is replayed with the AR cues and system speech, and each checkpoint is rated on necessity, timing, wording, and type of support.}
  \Description{Two screenshots of the assessment application. (a) Phase 1: on the left, a video player shows a first-person view of a garden path with playback controls, a timeline with a draggable marker, and a button labelled "I would provide support now"; on the right, a panel asks "What would you say or do at this point?" and shows the marked support point with its time, a text box, buttons to record voice, replay the moment or delete the point, and a Continue button. (b) Phase 2: the same view is replayed with blue AR arrows on the path; on the right, four questions each offer three choices: whether the intervention was necessary (Yes, No, Unsure), whether the timing was appropriate (About right, Too early, Too late), and whether the wording and the type of support were appropriate (Yes, Partly, No), followed by an optional comment by text or voice and a Save and continue button.}
  \label{fig:assessmentapp}
\end{figure*}

Assessments were completed individually at the partner organisation's centre in a web application built for this study (Figure~\ref{fig:assessmentapp}), three with the researcher present and seven with the researcher monitoring remotely; sessions averaged 52.9 minutes. In Phase 1 (blind marking) raters watched the seven clean videos in order and, at each moment they would themselves have supported, pressed "I would provide support now", adjusted the marker time, and recorded what they would say or do; the system's interventions could not be seen until all seven videos were complete. In Phase 2, the 15 checkpoints were played back and raters rated each on necessity (Yes / No / Unsure), timing (About right / Too early / Too late), wording, and type of support (Yes / Partly / No), with optional comments; a "No" to necessity skipped the remaining three. The two phases were designed to be compared, and raters' responses informed changes to the system before the First Use (Section 7.1).

\textbf{What raters were told.} Two narrated introductions opened the review application (full wording in Appendix~\ref{app:raters}). The first gave the person's profile as the system had it: a first name, a preference for warm, concise conversation, and an interest in fishing. The second gave the destination and purpose (travelling to the Library for weekly events, on a familiar route). Raters were not given the person's age, diagnosis, support needs or mobility, a map, the distance or the turn sequence. A "View context" button, which the instructions did not mention, repeated the introduction and showed an activity-goal line that differed between videos; two raters pressed it once each, and neither press affected the comparison below.

The 194 Phase 1 markers were reviewed by the first author; where a rater had recorded the same support action in consecutive markers (19 markers) they were joined, giving 175 episodes, each assigned a support type from what the rater recorded (one episode received two) and reviewed with two co-authors. For each of the 15 checkpoints and each of the 10 raters (150 comparisons), we then asked whether the rater had proposed the same kind of support anywhere in the same segment (segment-level policy correspondence, with timing reported separately); comparisons without a same-policy episode were classified as nearby different support if an episode of another type, not already matched to another checkpoint, fell within 5 s of the intervention, and otherwise as no corresponding support. A sensitivity analysis excludes the two raters who had taken part in the Field Observation.

The second author also independently classified 40 of the 194 unmerged Phase 1 markers (20.6\%), with original labels hidden. Policy agreement was 31/40 (77.5\%; $\kappa=0.73$), and layer agreement was 36/40 (90.0\%; $\kappa=0.82$). Six of nine disagreements concerned User-initiated clarification; two responses were Other. The original classification used the definition in Table~\ref{tab:policies}, under which User-initiated clarification answers any question or exchange the participant starts; the codebook prepared for both second-author checks mistakenly worded it more narrowly, as questions about the route or the activity. Three of the six clarification disagreements were answers to the wearer's question about a plant, which only the narrower wording excludes. With the narrower definition applied by the first author to every marker coded User-initiated clarification, same-policy correspondence was 47 of 150 (31.3\%) rather than 49 of 150 (32.7\%); the supplementary material gives the remaining disagreements and the comparisons that changed. The descriptive results retain the original assignments.

\subsection{Findings}

\textbf{Fit to the observed repertoire.} The first author's classification mapped all 175 Phase 1 episodes to the 15 policies (Table~\ref{tab:codes}). Coverage is a weak test by construction because the scenarios represented the repertoire.

\begin{table*}[t]
  \caption{Support types assigned to the 175 Phase 1 episodes (176 assignments, as one episode received two), grouped by the policy of Section 4.3.}
  \label{tab:codes}
  \small
  \begin{tabularx}{\textwidth}{Yr}
    \toprule
    \textbf{Policy} & \textbf{Episodes} \\
    \midrule
    Safety / hazard awareness & 52 \\
    Wellbeing / confidence & 34 \\
    Social navigation (proactive person warning 24; shared space 6; post-event teaching 1) & 31 \\
    User-initiated clarification & 19 \\
    Handover / boundary & 7 \\
    Route recall / user-led prompting & 7 \\
    Decision-point guidance & 6 \\
    Attention / distraction & 4 \\
    Social-emotional engagement & 4 \\
    Activity goal framing & 3 \\
    Route continuation & 3 \\
    Route correction & 3 \\
    Route initiation & 1 \\
    Destination recognition & 1 \\
    Arrival confirmation & 1 \\
    \midrule
    \textbf{Total} & \textbf{176} \\
    \bottomrule
  \end{tabularx}
\end{table*}

\textbf{Endorsement.} Of the 150 Phase 2 judgements, 127 (84.7\%) rated the intervention necessary, 16 (10.7\%) unsure, and 7 (4.7\%) unnecessary. In the follow-up ratings of the 143 interventions not judged unnecessary, support type was appropriate for 120 (83.9\%) and wording as given for 105 (73.4\%), with 35 (24.5\%) needing changes and 3 judged unusable. Requests to change wording clustered on Destination recognition (5/9), Route correction (5/10), and Hazard awareness (4/10): raters wanted instructions that named an action ("leave a little room" should be "let's step to the side", R06), simple object names, slower speech, and a system that did not speak over the participant. Two of the three unusable ratings concerned what the system did with the participant's own words; the third, on Route recall, came without a comment. At the Attention / distraction checkpoint the wearer asked what a plant was; the system said it could not identify it and offered to wait, and a wrong-direction cue then told them to turn around. Six raters would answer first, or suggest a way of finding out, before walking on ("clients would usually prefer a proper answer", R08). At the Handover checkpoint, where the wearer asked for their SW, R03 found the system "talking over the top of him" and R02 would call the SW at once; what the system said was the policy's confirming question (Section 5.2), preceded by a phrase the speech model had added on its own. Two interventions rated necessary by 9/10 and 10/10 therefore each drew an unusable wording rating.

\textbf{Segment-level policy correspondence.} In 49 of the 150 comparisons (32.7\%) the rater had, in the blind phase, proposed support of the same policy within the same segment; in 36 (24.0\%) a different kind of support within 5 s of the intervention; and in 65 (43.3\%) neither. Correspondence stood out at User-initiated clarification (10/10), Hazard awareness (9/10), Proactive person warning (8/10), and Handover (7/10); the other 11 checkpoints ranged from 0 to 3/10, so these four accounted for 34 of the 49 matches. Excluding the two raters who had taken part in the Field Observation gave 39 of 120 (32.5\%).

\textbf{Why proposal and endorsement diverged.} Phase 1 asked what support raters would initiate; Phase 2 asked whether they would accept support the system initiated. Of the 49 same-policy comparisons, 46 (93.9\%) were rated necessary, and so were 81 of the 101 comparisons in which the rater had not proposed the support (80.2\%). In the 36 comparisons where a rater proposed different support at the moment of the intervention, they had proposed support for another demand present at that moment, in 25 of them a safety one; at the arrival announcement, for example, five raters warned about the steps. In Phase 2 four of the five rated the announcement necessary, and two mentioned the steps again ("again, I would have added an alert stating that there is stairs", R01). Where raters had proposed nothing, some comments acknowledged support the rater had not proposed: two raters proposed the Wellbeing check, all ten rated it necessary, and it was "in tune with his body language" (R06). Before seeing the system, at least seven of the ten raters proposed the same support at four checkpoints, all tied to a visible or audible event; after seeing it, at least eight rated the intervention necessary at 12 of the 15. Disagreement remained on Social-emotional engagement (3 of 10 rated it necessary), Post-event teaching (5) and Route recall (6), whose fit depends on the person and the moment, as raters said ("good for clients with the ability to make those decisions", R09); in the Field Observation, too, asking the participant first rather than telling them was observed with five of the ten SWs.

\begin{figure*}[t]
  \centering
  \includegraphics[width=\linewidth]{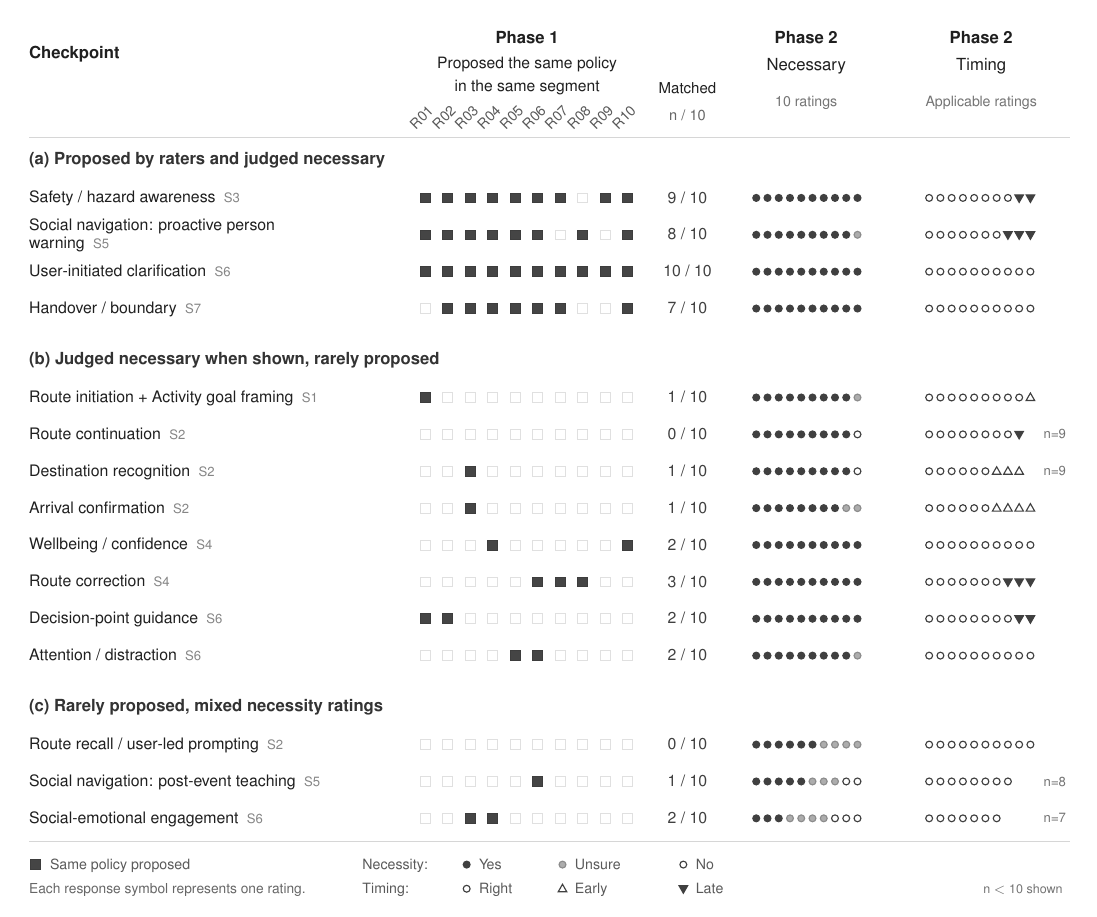}
  \caption{Segment-level policy correspondence between the phases. A filled square marks a rater (R01 to R10) whose Phase 1 proposal matched the checkpoint's policy within the same segment (49 of 150). The right-hand columns give Phase 2 necessity and timing responses and the checkpoint group of Section 6.3.}
  \Description{Segment-level policy correspondence between the SW Assessment phases. A filled square marks a rater (R01 to R10) whose Phase 1 proposal matched the system checkpoint's policy within the same segment under the original coding (49 of 150 comparisons). The right-hand columns give the Phase 2 responses on necessity and on timing, and the checkpoint group of Section 6.3: (a) proposed spontaneously and judged necessary, (b) judged necessary but rarely proposed spontaneously, (c) rarely proposed spontaneously with mixed necessity ratings. Matches out of ten raters were: Safety / hazard awareness 9, proactive person warning 8, User-initiated clarification 10 and Handover 7 in group (a); Route initiation with Activity goal framing 1, Route continuation 0, Destination recognition 1, Arrival confirmation 1, Wellbeing 2, Route correction 3, Decision-point guidance 2 and Attention 2 in group (b); Route recall 0, post-event teaching 1 and Social-emotional engagement 2 in group (c). Ratings of necessary out of ten were: Safety / hazard awareness 10, proactive person warning 9, User-initiated clarification 10 and Handover 10 in group (a); Route initiation with Activity goal framing 9, Route continuation 9, Destination recognition 9, Arrival confirmation 8, Wellbeing 10, Route correction 10, Decision-point guidance 10 and Attention 9 in group (b); Route recall 6, post-event teaching 5 and Social-emotional engagement 3 in group (c). Timing was rated too early for Arrival confirmation (4 raters), Destination recognition (3) and Route initiation with Activity goal framing (1), and too late for proactive person warning (3), Route correction (3), Safety / hazard awareness (2), Decision-point guidance (2) and Route continuation (1); all other timing ratings were about right.}
  \label{fig:corr}
\end{figure*}

\textbf{Temporal correspondence.} Matching the support function and matching the moment are distinct. In the 49 same-policy comparisons the offset between the rater's marker and the system's intervention had a median of +0.6 s (IQR -2.0 to +6.1 s) but ranged from -35.4 to +76.3 s, and requiring the episode to fall within $\pm$5 s reduced correspondence to 30 of 150 (20.0\%). Hazard awareness kept 8 of its 9 at 5 s, whereas Handover kept only 3 of 7: the request was registered within milliseconds, but the policy asked its confirming question and handed over about 6.4 s later, where raters would have acted at once. The Phase 2 timing ratings followed the kind of support (Figure~\ref{fig:corr}). Of the 143 applicable ratings, 124 (86.7\%) were about right, 8 too early, and 11 too late. Seven of the eight "too early" ratings fell on the two checkpoints that announce the destination, neither of which was ever judged late. Ten of the 11 late ratings concerned safety-related or directional interventions, none of which was ever judged early. "Too late" referred to wanting the warning slightly earlier than the system delivered it ("a little bit earlier just to give more notice", R08), a difference on the scale of the median 3.38 s from sampled frame to speech (Section 5.2); "too early" referred to a spatial difference, since the destination was placed where the library sign becomes visible whereas raters treated the doorway as arrival ("saying arrived when there's still stairs to go up ... might mislead them", R02).

\textbf{Three kinds of checkpoint.} Correspondence and endorsement together divide the 15 checkpoints into three groups (Figure~\ref{fig:corr}), describing the interventions as instantiated here rather than stable properties of the policies. The four checkpoints in group (a) were proposed by raters themselves and judged necessary; all respond to a visible event or an explicit request. The eight in group (b) were judged necessary when shown (8 to 10 of 10) but rarely proposed spontaneously (0 to 3 of 10); most are supports the system initiates to structure progress. The three in group (c), Route recall, Post-event teaching, and Social-emotional engagement, were rarely proposed spontaneously and received mixed necessity ratings. Group (b) has to be read against the videos: in the recall-to-arrival segment, 25 of the 30 episodes raters created were hazard or person warnings, and none of the 10 within 15 s of the Route recall utterance proposed asking first. Group (c) is where the judgement itself divided, and the comments locate the division in reading the person: R01 welcomed conversation "just to keep the participant's mind going" while R06 would save it for when the participant is "walking with more confidence". Endorsement and spontaneous proposal are therefore different measures; Section 8.2 takes up what each group means for the policies.

\textbf{What raters saw that the system did not warn about.} Raters also proposed support for features of the environment that the system gave no warning about: advance notice of steps and handrails (7 raters), poles in the path (4), the road edge and a car park driveway (6), and the path narrowing (2). The monitoring prompt listed such hazards, including vehicles, steps and surfaces, but asked only for an immediate conflict within a 60 cm corridor around the route (Appendix~\ref{app:vision}), so the system did not give advance notice of a place ahead of or beside the person. For the poles and the narrowing, the records do not show whether the model missed them or judged them not immediate.

\section{First Use}

The First Use is an exploratory case study of the same policies with the people they are for: how they were enacted on a real route, what adaptation they needed, and where support still passed to a person.

\subsection{Changes made after the assessment}

Three interaction changes were made before the First Use: a choice of voice, made by the participant before each session, after R03 noted that some clients will only have a support worker of one gender; a concise conversation mode that shortens utterances, following R06's and R08's requests for simpler language, used in all First Use sessions; and larger, more numerous arrows after a pre-deployment walk showed them hard to see in daylight. A clearer destination icon and more time for the participant to finish speaking, both suggested in the assessment, were not implemented.

First Use retained \texttt{gemma-4-31b} for vision and switched bounded decisions to that model via Cerebras for lower latency (median 0.67 s against 1.46 s), retaining the Attention and Wellbeing selector prompts. The stages therefore evaluated different implementation versions.

\subsection{Participants, route, and procedure}

\begin{figure}[t]
  \centering
  \includegraphics[width=\linewidth]{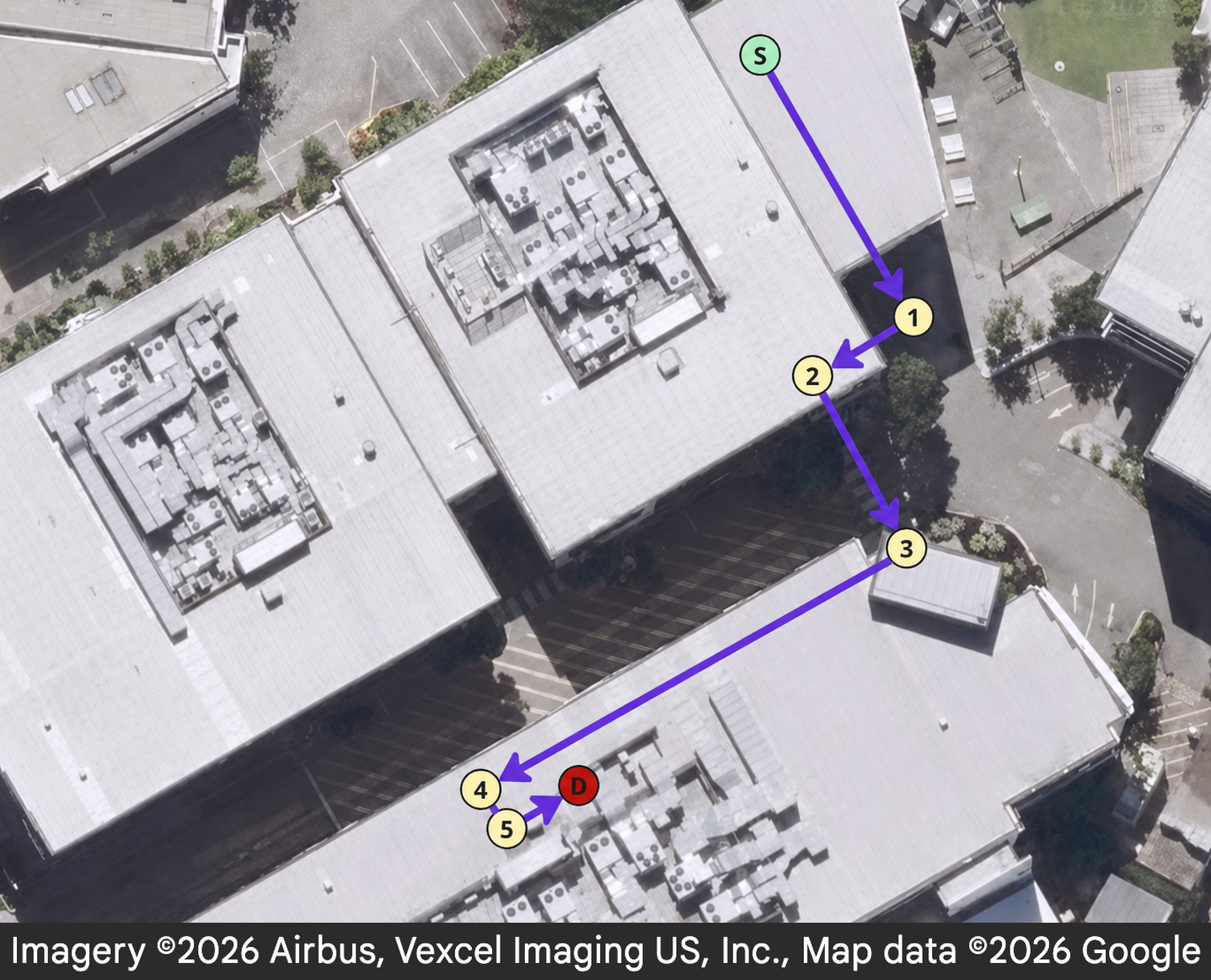}
  \caption{The First Use route (about 100 m): S start, 1 to 5 the turns, D the destination inside the centre.}
  \Description{Aerial photograph of buildings with the First Use route drawn as purple arrows between numbered points. From the start S the route runs straight to turn 1, turns right for a short leg to turn 2, turns left to turn 3, and turns right for the longest leg to turn 4. Turns 4 and 5 are two left turns close together at the entry to the building, and the destination D is a few metres beyond turn 5, inside the centre. The route is about 100 m long.}
  \label{fig:route}
\end{figure}

The First Use was conducted over two days at the partner organisation's community centre with five participants from the Field Observation (Table~\ref{tab:firstuse}); three (P05, P08, P11) had experienced arrows and an animated guide during the HoloLens walk of the Field Observation and two (P14, P15) wore the HoloLens for the first time, so "first use" refers to the policies rather than the device. The route was a fixed route of about 100 m from a footpath into the building, with five turns (Figure~\ref{fig:route}). Three SWs accompanied the sessions, two of whom (R01, R08) had been raters; the third was SW08, a different person from R08. In setup the researcher asked the SW for the participant's preferred name, interests, and route familiarity and asked the participant to choose a voice; the participant then tapped Start and the system introduced the activity and destination before beginning guidance, with the SW asked to intervene only for safety. After the walk, two items adapted from UMUX-Lite~\cite{lewis2013} were asked in plain language on a 5-point scale, followed by five short spoken questions. The main data were the server logs and the session video.

\begin{table*}[t]
  \caption{First Use participants. Prior HoloLens use refers to the HoloLens walk of the Field Observation; ratings are two items adapted from UMUX-Lite (1 to 5).}
  \label{tab:firstuse}
  \small
  \begin{tabular}{lllrrr}
    \toprule
    \textbf{ID} & \textbf{Age} & \textbf{Prior HoloLens use} & \textbf{Sessions} & \textbf{Easy to use} & \textbf{Could use on a short route} \\
    \midrule
    P05 & 18-24 & Yes & 1 & 5 & 5 \\
    P08 & 25-39 & Yes & 2 & 5 & 5 \\
    P11 & 18-24 & Yes & 1 & 5 & 5 \\
    P14 & 60+ & No & 1 & 2 & 3 \\
    P15 & 60+ & No & 1 & 5 & 5 \\
    \bottomrule
  \end{tabular}
\end{table*}

\subsection{Analysis}

For each session the first author extracted from the logs every intervention that reached the execution path, with its policy and triggering evidence, together with navigation events and the transcript. The logs link execution, speech generation and playback only approximately, so counts are based on execution-path records (Table~\ref{tab:enactment}), and whether an utterance was delivered and what the participant did next was established from the session video for the interventions reported below; where log and video disagreed, the video was taken as the record of what happened. Situations in which a person rather than the system provided support are reported as handover. Timelines and readings were reviewed with two co-authors.

\subsection{Findings}

\textbf{Operation.} All five participants reached the destination and the Handover policy did not fire automatically in any session. Six sessions were run: in the Day 1 sessions of P08 and P11 the server could not connect to the external model and speech services, so only the arrows operated; P08 repeated the session the next day with full support, and the analysis below uses that session.

\textbf{Policy enactment.} In the four sessions in which full support operated (P05, P08, P14, and P15), 13 of the 15 policy categories reached the execution path (Table~\ref{tab:enactment}) after eight initialisation-related Route correction and Attention events were excluded (in each session, one Route correction and one Attention event fired before walking because the initial device position lay outside the route). The two policies not recorded were User-initiated clarification and Handover / boundary. Execution breadth does not mean that all 13 policies were substantively or independently exercised: Decision-point guidance and Route continuation occurred as routine route progress, the five remaining Attention events all arose during route recovery (one after a remark by the participant), and both Wellbeing checks, in P05, followed a sustained stop rather than expressed discomfort. Several policies therefore occurred only once or as part of routine navigation or recovery, and the First Use is not a substantive evaluation of each of them.

\begin{table*}[t]
  \caption{Interventions that reached the execution path in the four full-support sessions, by policy (n = 77; eight initialisation-related events and one pre-empted Route recall candidate excluded). Counts are runtime invocations, not confirmed deliveries. Route initiation and Activity goal framing share one invocation; Decision-point guidance includes turn previews and turn cues; Route correction combines recovery and wrong-direction cues; the P05 person warning is listed under Social navigation. No arrival was registered for P05 because the headset lost its position about 2 m before the destination point. User-initiated clarification has no trigger of its own: the speech model answers the participant in conversation (Table~\ref{tab:app-policies-b}), so it leaves no entry here; participants' spontaneous utterances are reported in the text.}
  \label{tab:enactment}
  \small
  \begin{tabular}{lrrrrr}
    \toprule
    \textbf{Policy} & \textbf{P05} & \textbf{P08} & \textbf{P14} & \textbf{P15} & \textbf{All} \\
    \midrule
    Route initiation + Activity goal framing & 1 & 1 & 1 & 1 & 4 \\
    Decision-point guidance & 6 & 9 & 9 & 7 & 31 \\
    Route correction / error recovery & 1 & 0 & 8 & 2 & 11 \\
    Arrival confirmation & 0 & 1 & 1 & 1 & 3 \\
    Hazard awareness & 3 & 0 & 0 & 1 & 4 \\
    Social navigation (proactive person warning) & 1 & 0 & 0 & 0 & 1 \\
    Route continuation & 1 & 2 & 1 & 1 & 5 \\
    Destination recognition & 1 & 1 & 1 & 1 & 4 \\
    Route recall & 1 & 1 & 1 & 0 & 3 \\
    Wellbeing / confidence & 2 & 0 & 0 & 0 & 2 \\
    Attention / distraction & 1 & 0 & 3 & 1 & 5 \\
    Social-emotional engagement & 1 & 1 & 1 & 1 & 4 \\
    User-initiated clarification & 0 & 0 & 0 & 0 & 0 \\
    Handover / boundary & 0 & 0 & 0 & 0 & 0 \\
    \midrule
    \textbf{Total} & \textbf{19} & \textbf{16} & \textbf{26} & \textbf{16} & \textbf{77} \\
    \bottomrule
  \end{tabular}
\end{table*}

\textbf{Route recall.} Route recall ran in P05, P08, and P14. In P05 and P08, for which the video was reviewed in detail, neither participant chose the next direction: both answered "I don't know", and Decision-point guidance, a separate runtime policy invocation, then resumed movement once the arrows reappeared, although both walk this route weekly. With the divided necessity judgement on this checkpoint in the assessment (6 Yes, 4 Unsure), these cases suggest that route familiarity alone is an insufficient runtime signal for recall prompting.

\textbf{Conversation.} Spontaneous participant utterances numbered 0 to 3 per session, replies to Social-emotional engagement were short ("No", "New Zealand music"), and because the conversation instruction closes the exchange after a brief response, interaction mostly ended as a single short exchange, unlike the multi-turn conversation SWs sustained. Short, quiet utterances were also mis-transcribed (P05's "I don't know" as another language), and in one instance with P08 such a transcription entered the conversation state and shaped the system's reply.

\textbf{Handover.} Situations requiring a person's judgement or intervention arose twice, both outside the Handover policy. P05, at a short pedestrian crossing, asked the researcher rather than the system whether it was all right to cross. P14 moved in a different direction even after repeated Route correction and recovery arrows, and the SW and researcher intervened directly; the SW explained that P14 has difficulty distinguishing spoken left and right.

\textbf{Participant feedback.} P14 found the voice hard to understand, wanted more guidance, and could not tell which of the differently coloured cues to follow when route arrows, recovery arrows, the recovery turn cue, and turn chevrons were displayed together during repeated deviation (Figure~\ref{fig:arrows}). P05 also wanted more guidance and P08 rated some spoken guidance as too early.

\textbf{Language-model decisions.} Across the assessment recordings and the First Use, the two selectors made 30 intervene-or-defer judgements (Attention 11, Wellbeing 19), deferring 12 of the 19 Wellbeing and 1 of the 11 Attention candidates; four of the Attention interventions came at session start, before walking. To gauge what the model added, we compared every judgement with a simple rule fixed before the comparison (Appendix~\ref{app:judgements} gives the rule and a summary; the supplementary material lists every judgement, with examples). The rule reproduced 24 of the 30 judgements. Seven assessment judgements fell within the clips raters marked blind in Phase 1. Within 5 s of the two Wellbeing interventions, three raters (Segment 7) and none (Segment 4) had proposed a wellbeing check; no rater proposed refocusing near the Attention intervention, which followed a route correction that three raters had proposed. Only one judgement was rated directly (the Wellbeing check in Segment 4, necessary 10/10), and no Attention-selector judgement was rated. The judgements therefore mostly matched simple context rules; the records do not show that the model decides when to support better than rules would. These judgements also reflect the selectors as configured: a different prompt or context would change them.

\section{Discussion}

\subsection{Support extends beyond route guidance}

RQ1 asked what support SWs provide during community wayfinding, and what situational cues inform that support. Existing systems have primarily adapted navigation guidance, and in some cases aspects of the user's state and the surrounding environment (Section 2.2). The Field Observation indicates that the support people actually receive during accompanied journeys extends further, to adapting the manner of support itself. Of the 151 observed episodes, 86 adjusted the support to the person and the situation, attending to the person's attention, confidence, and autonomy, to the shared space, and to the activity the trip was for. Two of these functions had no runtime precedent that we could find in the wayfinding literature reviewed in Section 2. The contribution on the side of content is therefore not simply a larger set of wayfinding functions, but a broader account of what adaptation in wayfinding support has to respond to.

This broader repertoire is consistent with prior work showing that wayfinding support can depend on more than route state alone (Section 2.2)~\cite{viswanathan2011,teipel2016,sejunaite2017,wang2026proxy}. Our findings complement this work by showing how such broader forms of support arise in SWs' moment-to-moment practice and by bringing them together within a common policy repertoire rather than treating them as separate system features.

This repertoire also shows how wayfinding for people with intellectual disability differs from the two cases navigation technology mostly serves. Mainstream navigation apps give the route and leave the rest to the traveller: relating a map or a turn instruction to the street, keeping the goal in mind, and deciding when to check again or ask for help, assumptions that already fail for many users with less formal training in reading maps and graphics~\cite{jena2021}. Much assistive navigation research has addressed people who are blind or have low vision~\cite{real2019}, and it addresses a different gap. Because the traveller cannot see, or cannot fully see, the surroundings, systems concentrate on precise positioning and on conveying what sighted travellers perceive, such as obstacles, the walking surface, landmarks and points of interest~\cite{real2019,sato2017navcog3}. The participants in this study could see the route and its hazards. More than half of the observed episodes (86 of 151) were Adaptive Support, which focuses on the user: how they were feeling, where their attention was, and whether they could find the way themselves.

This support did not always supply the next answer immediately. Five of the ten SWs sometimes prompted the participant to recall the way, choose a direction, or find the destination themselves, and reflection after a shared-space encounter was also observed. The occurrence of these forms of support in SW practice establishes them as part of the observed repertoire. Whether a system should enact them in a particular moment is a separate question. Our own implementation of recall prompting should not be read as an endorsement of it. In the First Use, P05 and P08 answered "I don't know" to it (Section 7.4), and the present study cannot say which participants such prompting suits. Conversational support was likewise part of the repertoire. SWs sustained it over several turns, whereas in the First Use the exchanges the system opened ended after a single short reply. Whether and when a system should enact these conversational and non-directive forms of support is where the assessment divided, as discussed in Section 8.2.

\subsection{SWs endorsed interventions they had not independently proposed}

RQ2 compared SWs' evaluations of the implemented interventions with their independently proposed support. Raters judged 84.7\% necessary when shown, but proposed the same policy in about a third of comparisons, and within 5 s in about a fifth. Endorsement describes a judgement of the presented intervention; blind marking records what raters proposed in this video task. The two measures diverged most for system-initiated support.

The gap followed the kind of support. Support tied to a visible event or an explicit request, such as a hazard, an approaching person, a question, or a request for help, was both proposed and endorsed. Support that the system initiates to structure progress, such as the next direction, a check-in when the person has stopped, or a word to keep going, was endorsed almost unanimously but rarely proposed, even though directions were among the supports SWs were observed giving most often. Such support may be woven into walking with someone rather than singled out on review, or raters may have known too little of the route and person; the data cannot separate these. For practice-derived policies this means that being endorsed when enacted is not the same as being the support an SW proposed: the policies cover what SWs do, but not by itself when SWs would do it. For three policies, Route recall, Post-event teaching, and Social-emotional engagement, proposals were rare and necessity ratings mixed; comments concerned whether this participant, at this moment, would benefit (Section 6.3). Section 8.3 returns to who can make that judgement.

Phase 2 also identified premature arrival announcements and late safety-related or directional support (Section 8.4). Delivery latency likely contributed to lateness, but its effect was not isolated from trigger timing. Comparing phases specifically exposed the gap between proposal and endorsement. This distinction complements mixed-initiative and just-in-time assistance research, which treats whether and when to intervene as decisions in their own right~\cite{horvitz1999,klasnja2012}, and evaluations based on acceptance, task outcomes, or experienced timing~\cite{wang2026proactive,kuang2024}. Because the scenarios represented the repertoire, they also provided limited opportunity to identify support outside it.

\subsection{Some support decisions still pass to a person}

RQ3 asked, as an exploratory case study, how the policies are enacted in first use, what adaptations they need, and when support still passes to a person. In the First Use this happened twice, both times outside the Handover policy, which hands over only after the person accepts an offer of human help. The two cases mark different boundaries. In the first, P14 kept walking in the wrong direction through repeated spoken redirections and recovery arrows until the SW stepped in. The policy did what it was specified to do; the specification simply had no way of treating a redirection that went unheeded as a reason to hand over (Section 8.4). In the second, P05 asked the researcher, rather than the system, whether it was safe to cross the road. This was a judgement the system was not designed to make, and the participant took it to a person. Some participants in a bus-travel study likewise looked to the researcher for affirmation before acting~\cite{davies2010}. The crossing therefore calls for a division of labour rather than a new policy. Announcing the approach to a road is within the system's reach, and raters asked for it (Section 6.3). Deciding whether it is safe to cross at that moment is safety-critical, depends on traffic that the monitoring evidence does not cover, and had already been taken to a person. What the system owes that moment is to stay quiet while the exchange lasts and to resume afterwards.

The second case is consistent with accounts of interdependence in assistive technology, in which access is produced through contributions from the person, other people, and technology rather than by any one of them alone~\cite{bennett2018}. Several aspects of the present work point the same way. The policies were derived from SW practice because SWs already form part of how this population is supported; the Handover policy exists so that support can pass to a person; and the clearest wording objections in the assessment came where the system confirmed a request for the SW instead of acting on it. A relational view of assistive technology~\cite{soro2019} accordingly frames the design target as support distributed across the person, the technology, and the people accompanying them. Two implications follow for practice-derived policies. The first is that the system should respond to more than an explicit request for human help: repeated ineffective support is a reason to hand over (Section 8.4), and a person turning to someone nearby is a moment to stay quiet and then resume. The second is that not every policy decision needs to be inferred from runtime evidence. The divided judgements on the group (c) checkpoints suggest that some interventions depend on knowledge of the individual that the immediate situation does not supply~\cite{carmien2008}.

Interdependence also stresses what people with disabilities contribute to their own access, a contribution that is often understated~\cite{bennett2018}, and the repertoire reflects it. It was coded from SWs and participants walking together, and some of what SWs did answered the participant: 8 episodes were questions or exchanges the participant started, 6 of the 11 Attention episodes began with a topic the participant raised, and in the 10 Route recall episodes the SW withheld directions and asked the participant to recall the route, a practice related to response prompting in special education~\cite{wolery1992}. This is the competency-based stance described in Section 2.4: support starts from what the person can already do. SWs carried out the structured assessment because it compared the system's support with their own practice. Participants' own views come from the five First Use participants, and they differed: P05 and P14 wanted more guidance, whereas P08 found some spoken guidance too early (Section 7.4). P05 and P08 both answered "I don't know" to the system's recall prompt, and the present data cannot tell whether this reflects the prompt itself, an unfamiliar voice with no body, or not wanting to be quizzed. Such differences could be set before a session rather than inferred during it. Some settings already work this way: participants were asked which voice they preferred, and a familiar-route setting, entered after asking the SW, enables Route recall. Whether the system asks before giving directions, and how much it speaks, could be set in the same way with the person and those who support them, so that they take part on their own terms~\cite{soro2019}.

\subsection{Implications for specifying and implementing practice-derived policies}

The SW Assessment and the First Use exposed requirements of two kinds: how a policy must specify its cue, conditions, order of actions, and handover, and what the system must be able to perceive and deliver, and how quickly, for the policy to be enacted as specified. Table~\ref{tab:implications} summarises them.

\begin{table*}[t]
  \caption{Implications for specifying and implementing practice-derived policies, with the evidence for each from the SW Assessment and the First Use. The first four concern how a policy is specified; the last four concern what the system must perceive and deliver.}
  \label{tab:implications}
  \begingroup
  \footnotesize
  \setlength{\tabcolsep}{6pt}
  \renewcommand{\arraystretch}{1.08}
  \begin{tabularx}{\textwidth}{@{}
    >{\hsize=.78\hsize\linewidth=\hsize\raggedright\arraybackslash\bfseries}X
    >{\hsize=1.11\hsize\linewidth=\hsize\raggedright\arraybackslash}X
    >{\hsize=1.11\hsize\linewidth=\hsize\raggedright\arraybackslash}X@{}}
    \toprule
    Implication & \textbf{What the studies showed} & \textbf{What to change} \\
    \midrule
    \rowcolor{black!6}[0pt][0pt]
    \multicolumn{3}{@{}l@{}}{\rule{0pt}{12pt}\hspace{3pt}\textbf{Specifying the policy:} \mdseries its cue, conditions, order of actions and handover} \\[4pt]
    Define arrival by the practical endpoint & Four raters found the arrival announcement premature; the destination was set where the library sign becomes visible & Place arrival where the activity ends: the entrance or the relevant point inside \\
    \addlinespace[4pt]
    Answer before redirecting & Six raters would answer an off-task question before returning to the route & Make the order of the two actions part of the policy \\
    \addlinespace[4pt]
    Treat repeated ineffective support as a handover condition & P14 kept walking the wrong way through repeated corrections until the SW stepped in & Count repetitions of an unheeded cue, then hand over or change the form of support, for example a landmark instead of left or right (shown with written directions for travellers with acquired brain injury~\cite{lemoncello2010}) \\
    \addlinespace[4pt]
    Act on an explicit request without asking again & Raters heard the confirming question as talking over the wearer & Guard against misrecognition in transcription, not with a second question \\
    \addlinespace[5pt]
    \rowcolor{black!6}[0pt][0pt]
    \multicolumn{3}{@{}l@{}}{\rule{0pt}{12pt}\hspace{3pt}\textbf{Perceiving and delivering:} \mdseries what the system must detect, show and say, and how quickly} \\[4pt]
    Make the display agree with safety warnings & Warnings were spoken only and the route arrows stayed in place; participants in the formative work followed arrows over their surroundings & Mark the hazard or the side to pass; this was tried in an early version and dropped because of processing delay \\
    \addlinespace[4pt]
    Warn ahead, not only at a conflict & Raters warned of steps, poles, the road edge and a driveway; the prompt listed such hazards but asked only for immediate conflicts & Specify advance notice of a place ahead; detection reliability was not established \\
    \addlinespace[4pt]
    Deliver safety-related support earlier & Ten of 11 late ratings were safety or directional cues; frame to speech took 3.38 s, three to four metres at walking pace, mostly the remote call and speech generation & Shorten delivery with on-device inference or a faster hosted model; examine trigger timing separately \\
    \addlinespace[4pt]
    Hold delivered speech to the approved wording & The speech model added a phrase before the Handover question, and raters judged the whole utterance & Constrain the utterance delivered, not only the approved intent \\
    \bottomrule
  \end{tabularx}
  \endgroup
\end{table*}

\subsection{Implications for broader cognitive support needs}
 
Several forms of support in the policy set have counterparts with other groups, such as reassurance in mild cognitive impairment~\cite{sejunaite2017} and context-sensitive prompting in dementia~\cite{mihailidis2008,hoey2010}, so deriving runtime support from observed practice may be relevant beyond intellectual disability. We do not claim that the 15 policies transfer unchanged: support relationships, risks and abilities differ (in dementia, support during travel often comes from family members rather than support workers), so extending this work means starting again from the support practices of the people involved.

\section{Limitations}
 
The implementation runs on a single pre-authored route to a single destination. Choosing where to go, planning a route, and re-planning after a deviation were outside what was built and therefore outside what was evaluated. Because much of the support operationalised was conversational, the studies were limited to people who communicate verbally and who receive SW support when travelling, and the policy set as implemented assumes spoken interaction.
 
The Field Observation records enacted support rather than occasions when SWs deliberately gave none. The second-author checks assessed application of the final codebook to small samples, not independent policy derivation, episode boundaries, or situational-cue interpretation. Correspondence remains dependent on the original coding; the independent checks do not resolve all classification disagreements. The first author performed the original analyses, and the assessment scenarios were acted by that author to represent all policies. Two raters had participated in the Field Observation; excluding them changed correspondence by 0.2 percentage points. The three-point timing scale does not distinguish small from large delays. Intended users took part in the walks from which the repertoire was coded, in co-design and in the First Use, but did not conduct the structured intervention assessment. Phase 2 did not ask raters why they accepted support they had not proposed, comments were optional (61 of 150 ratings), raters knew little about the person and the route, which may have lowered proposals of route- and person-dependent support, and each scene was staged to show a policy at work in a system the research team built, which may have raised endorsement. Only one model judgement was rated directly, and the 23 outside the rated clips have no comparison with raters. The system does not detect distraction shown only by lingering or slowing, for which gaze and head-movement signals from the headset are a direction, and when a passer-by unsettles the person it can warn about space but not reassure them.
 
The First Use involved five participants on one short, familiar route, and, as Section 7.4 reports, several policies were exercised only once or as part of routine navigation or recovery, so it is not a substantive evaluation of each policy. Three of the five participants had worn the HoloLens during the Field Observation, and two sessions ran with visual guidance only after a connectivity failure. The two rating items adapted from UMUX-Lite (Table~\ref{tab:firstuse}) are reported for completeness rather than interpreted: four participants gave the top score on both, one of them after a session with arrows only, and acquiescence is well documented in interviews with people with intellectual disability~\cite{finlay2002}.

\section{Conclusion}

Wayfinding systems for people with cognitive support needs have largely been designed to guide the route. The support workers who walk with people do more than this: they decide, moment by moment, what support is needed. This paper took that practice as the source of what support a system provides and in which situations. From 151 observed episodes we derived 15 support policies, most of which adapt the manner of support to the person and the situation rather than to route progress alone, and implemented them in an AR wayfinding system so that each policy remains traceable to the observed practice from which it was derived. Ten SWs then assessed the policies as implemented, in two phases. They judged most of the system's interventions necessary, but had proposed the same kind of support before seeing the system in about a third of comparisons. Their ratings of timing and wording also identified specific changes: to where arrival is defined, to handover after an explicit request, and to how quickly safety-related support is delivered. In the First Use, the practice-derived policies were enacted in a working wayfinding system, and the sessions showed where their runtime conditions and handover boundaries need revision. A correction repeated without effect was not registered as a reason to hand over, and one participant took a safety judgement to a person rather than to the system. Deriving policies from observed practice gives each of them a traceable basis. Some enactment decisions still depend on a judgement about the person that neither route state nor a configured profile supplied in our implementation, and additional conditions for when support should pass to a person remain to be specified.

\begin{acks}
We are grateful to our participants and the support workers for sharing their time and perspectives with us. The first author was supported by a QUT Postgraduate Research Award Scholarship, a QUT Tuition Fee Sponsorship and a Research Centre Top Up Scholarship from the QUT Centre for Robotics. This material is based upon work supported by the Google Cloud Research Credits program with the award GCP19980904.
\end{acks}

\bibliographystyle{ACM-Reference-Format}
\bibliography{paws}

\clearpage
\appendix

\section{Implementation detail}
\label{app:impl}

This appendix documents the implementation that Sections 5 to 7 refer to. The facts come from the session logs of the assessment source recordings and of the First Use, and from the code at the revisions that ran in each. The full prompts, the per-policy speech instructions, the list of selector judgements and further analysis detail are in the supplementary material.

\subsection{Runtime components and the three stages}
\label{app:arch}

\begin{figure}[htbp]
  \centering
  \includegraphics[width=\linewidth]{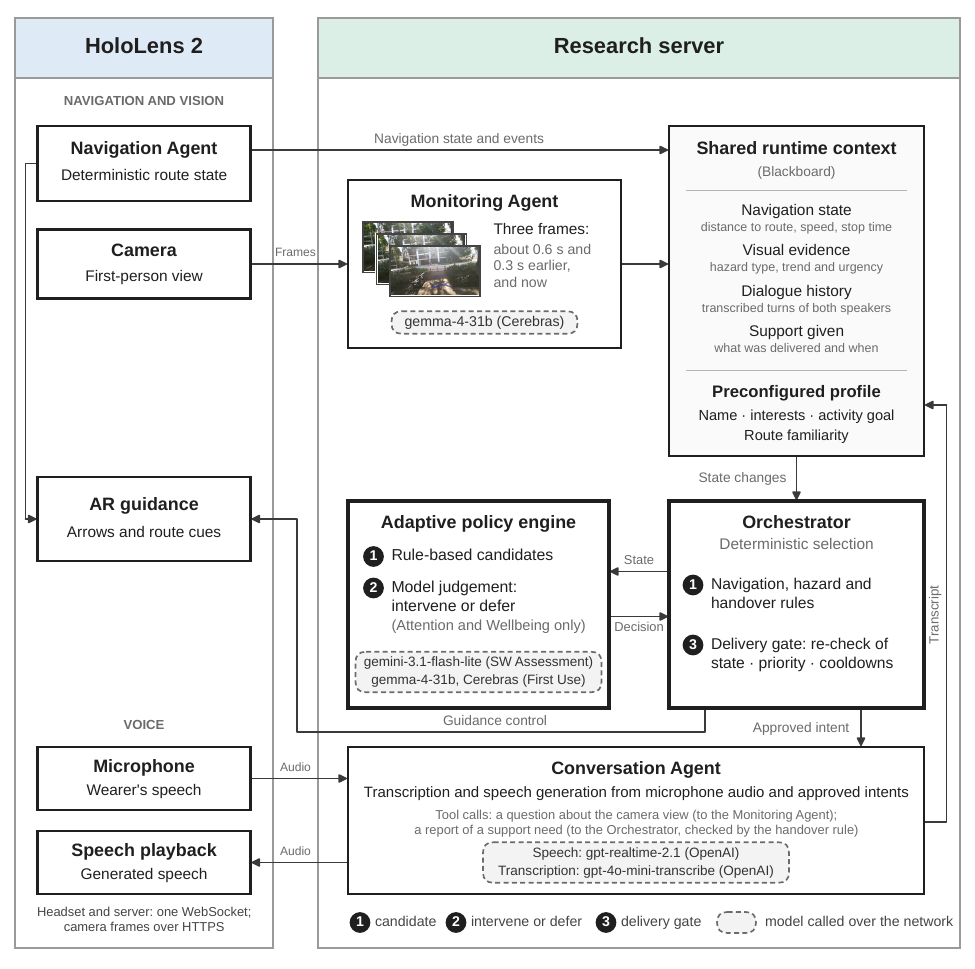}
  \caption{Runtime components of the implementation. The headset computes navigation state and renders the AR cues; visual monitoring, conversation, policy evaluation and arbitration run on a research server, which calls external models (dashed outlines). Numbers mark the three stages at which the timing of support is set: (1) a rule generates a candidate, (2) for Attention and Wellbeing a language model judges whether to intervene or defer, (3) the Orchestrator re-checks the current state before delivery.}
  \Description{Runtime architecture divided between HoloLens 2 and a research server. On the headset, a Navigation Agent computes route state and drives the AR guidance; a camera, a microphone and speech playback connect to the server. On the server, a Monitoring Agent sends three camera frames per analysis to a vision model and writes visual evidence to a shared runtime context, which also holds navigation state, dialogue history, the support already given and a preconfigured profile. The Orchestrator receives state changes from the shared context, passes the state to the adaptive policy engine and receives its decision. Stage 1, rule-based candidates, appears in both the policy engine and the Orchestrator; stage 2, a model judgement to intervene or defer for Attention and Wellbeing only, in the policy engine; stage 3, the delivery gate, in the Orchestrator. The Orchestrator sends guidance control to the headset and approved intents to a Conversation Agent, which transcribes microphone audio, generates speech for playback and returns transcripts to the shared context. External models are marked: one for visual monitoring, one for the policy judgement, and two in the Conversation Agent, one for speech and one for transcription.}
  \label{fig:arch}
\end{figure}

Figure~\ref{fig:arch} shows the runtime components. The headset owns the route and sends navigation state and events to a research server about five times a second; the server also takes the headset's camera stream and keeps a shared state of navigation, conversation and visual evidence. The visual guidance consists of arrows only (Figure~\ref{fig:arrows}). The earlier prototype also showed an animated guide (Section 7.1); we removed it because in the earlier walks participants tended to watch the guide more than their surroundings, and so that the SW Assessment and the First Use would concern the support policies. On the headset, the route arrows are set about 0.5 m below the wearer's eye level, measured at the start of the route, and the chevrons are shown only at a turn point. A cue that lies behind a real surface mapped by the headset is hidden by that surface. Support decisions pass through three stages.

\begin{enumerate}
  \item \textbf{Candidate.} Each policy has a rule-based condition on the shared state (Tables~\ref{tab:app-policies-a} and~\ref{tab:app-policies-b}). When it holds, the policy opens an episode.
  \item \textbf{Intervene or defer.} For Wellbeing / confidence and Attention / distraction, a language-model selector decides whether to intervene now or defer (Section~\ref{app:selectors}); while it defers, the episode is re-evaluated every 5 s until it ends. For the other policies the rule decides, except User-initiated clarification, which the speech model answers in conversation.
  \item \textbf{Delivery gate.} Before anything is spoken, the Orchestrator re-checks the current state (for example, that the person is still off route) and applies the speech priority: safety (hazard warnings), then navigation (navigation cues, route recovery, refocusing), then conversation (the other adaptive support).
\end{enumerate}

\subsection{Policy conditions and parameters}
\label{app:policies}

Tables~\ref{tab:app-policies-a} and~\ref{tab:app-policies-b} give, for each policy, the condition that generates a candidate, who decides and what the delivery gate checks, and which part was observed and which was designed. The situation each policy responds to was observed (Table~\ref{tab:policies}); every numeric parameter was set during implementation. The values are those of the First Use. The assessment videos were recorded with an earlier version of the server, in which the voice-activity detection threshold of the speech API was set to 0.8 instead of 0.9 and which was revised during the day of recording (Route continuation, Route recall, Destination recognition and Handover); the supplementary material gives the earlier values and what the logs show for each video. Six policies can be switched off: Wellbeing / confidence, Attention / distraction, Route continuation, Route recall, Social-emotional engagement, and the post-event teaching of Social navigation. All six were on in the First Use. For the assessment videos they were set per video to stage its scenario: all but Route recall in Segments 1, 4 and 6; Route continuation and Route recall in Segment 2; post-event teaching and Wellbeing in Segment 5; and Wellbeing only in Segments 3 and 7.

\begin{table*}[htbp]
  \caption{Conditions and parameters of the Core Navigation and Safety \& Boundary policies. The situation each policy responds to was observed; the last column gives the parameters and other choices set in implementation.}
  \label{tab:app-policies-a}
  \begingroup
  \footnotesize
  \setlength{\tabcolsep}{5pt}
  \renewcommand{\arraystretch}{1.06}
  \newcommand{\bi}{\par\hangindent=0.95em\hangafter=1\relax\makebox[0.95em][l]{\rule[0.32ex]{0.3em}{0.3em}}}
  \newcommand{\badge}[1]{{\setlength{\fboxsep}{1.6pt}\setlength{\fboxrule}{0.3pt}\fcolorbox{black!45}{black!4}{\scriptsize #1}}}
  \begin{tabularx}{\textwidth}{@{}>{\raggedright\arraybackslash}p{2.9cm}Y>{\raggedright\arraybackslash}p{4.55cm}@{}}
    \toprule
    \textbf{Policy (decided by)} & \textbf{Runtime condition and delivery} & \textbf{Set in implementation} \\
    \midrule
    \rowcolor[HTML]{E3EFE3}[0pt][0pt]
    \multicolumn{3}{@{}l@{}}{\rule{0pt}{12pt}\hspace{3pt}\textbf{Core Navigation} (4 policies)} \\[3pt]
    \textbf{Route initiation / route transition}\par\vspace{1.5pt}\badge{Rule} & \bi \textbf{When:} navigation starts on the headset. \bi \textbf{Then:} spoken when idle; protected from interruption; turn previews held back at the start. & \bi Turn previews held back: 5~s \\
    \addlinespace[2pt]\arrayrulecolor{black!18}\cmidrule(l{0pt}r{0pt}){1-3}\arrayrulecolor{black}\addlinespace[2pt]
    \textbf{Decision-point guidance}\par\vspace{1.5pt}\badge{Rule} & \bi \textbf{When:} headset turn-preview and turn-execute events, for turns of a minimum angle. \bi \textbf{Then:} the execute cue is held back just after the preview; Route recall may go first at a familiar junction. & \bi Turn preview: at 5~m \bi Turn execute: at 2~m \bi Minimum turn: 35$^{\circ}$ \bi Turn counts as passed: at 0.5~m \bi Execute cue held back: within 4~s of the preview \\
    \addlinespace[2pt]\arrayrulecolor{black!18}\cmidrule(l{0pt}r{0pt}){1-3}\arrayrulecolor{black}\addlinespace[2pt]
    \textbf{Route correction / error recovery}\par\vspace{1.5pt}\badge{Rule} & \bi \textbf{When:} off route, or walking in the wrong direction. \bi \textbf{Then:} immediate; protected; ends when back on the route. & \bi Off route: beyond 0.8~m for 2~s, held 1~s more on the server \bi Wrong direction: in 3 of 5 observations, with speed $\geq$ 0.12~m/s, more than 110$^{\circ}$ from the next waypoint and within 60$^{\circ}$ of the previous one \bi Back on the route: within 0.4~m \\
    \addlinespace[2pt]\arrayrulecolor{black!18}\cmidrule(l{0pt}r{0pt}){1-3}\arrayrulecolor{black}\addlinespace[2pt]
    \textbf{Arrival confirmation / route completion}\par\vspace{1.5pt}\badge{Rule} & \bi \textbf{When:} headset destination-reached event. \bi \textbf{Then:} after Destination recognition; delayed after a continuation cue. & \bi Destination reached: within 0.8~m \bi Delay after a continuation cue: 2~s \\
    \addlinespace[5pt]
    \rowcolor[HTML]{DFE9F5}[0pt][0pt]
    \multicolumn{3}{@{}l@{}}{\rule{0pt}{12pt}\hspace{3pt}\textbf{Safety \& Boundary} (2 policies)} \\[3pt]
    \textbf{Safety / hazard awareness}\par\vspace{1.5pt}\badge{Rule} & \bi \textbf{When:} one visual analysis of three frames in time order returns an immediate hazard that intersects or blocks the route corridor (object, vehicle or bicycle, animal, narrow passage, surface or level change). \bi \textbf{Then:} highest priority; immediate; protected; not repeated straight away; cleared once the hazard is no longer reported. & \bi Route corridor: 60~cm \bi Not repeated within: 8~s \bi Cleared after: two analyses without the hazard \\
    \addlinespace[2pt]\arrayrulecolor{black!18}\cmidrule(l{0pt}r{0pt}){1-3}\arrayrulecolor{black}\addlinespace[2pt]
    \textbf{Handover / boundary condition}\par\vspace{1.5pt}\badge{Rule} & \bi \textbf{When:} explicit request for human help in the transcript, or a repeated request to rest or report of feeling tired or unwell after the supportive sentence. \bi \textbf{Then:} asks a confirming question and hands over only on an affirmative answer; the question is repeated only if the person asks for help again. After a request to pause: one supportive sentence, and other adaptive support is held. & \bi Question not repeated within: 8~s \bi Other adaptive support held: 30~s \bi Designed: the confirming question \\
    \bottomrule
  \end{tabularx}
  \endgroup
\end{table*}

\begin{table*}[htbp]
  \caption{Conditions and parameters of the Adaptive Support policies, set out as in Table~\ref{tab:app-policies-a}. Social navigation is implemented as two interventions.}
  \label{tab:app-policies-b}
  \begingroup
  \footnotesize
  \setlength{\tabcolsep}{5pt}
  \renewcommand{\arraystretch}{1.06}
  \newcommand{\bi}{\par\hangindent=0.95em\hangafter=1\relax\makebox[0.95em][l]{\rule[0.32ex]{0.3em}{0.3em}}}
  \newcommand{\badge}[1]{{\setlength{\fboxsep}{1.6pt}\setlength{\fboxrule}{0.3pt}\fcolorbox{black!45}{black!4}{\scriptsize #1}}}
  \begin{tabularx}{\textwidth}{@{}>{\raggedright\arraybackslash}p{2.9cm}Y>{\raggedright\arraybackslash}p{4.55cm}@{}}
    \toprule
    \textbf{Policy (decided by)} & \textbf{Runtime condition and delivery} & \textbf{Set in implementation} \\
    \midrule
    \rowcolor[HTML]{E3EFE3}[0pt][0pt]
    \multicolumn{3}{@{}l@{}}{\rule{0pt}{12pt}\hspace{3pt}\textbf{Adaptive Support} (9 policies)} \\[3pt]
    \textbf{Route continuation / path maintenance}\par\vspace{1.5pt}\badge{Rule} & \bi \textbf{When:} a manoeuvre has just been completed and the person is walking steadily on the route. \bi \textbf{Then:} spaced from earlier cues, from Destination recognition and from other speech. & \bi Steady walking: settled for 1~s within a 10~s window, speed $\geq$ 0.15~m/s, stopped $\leq$ 1~s, heading within 70$^{\circ}$ \bi Between cues: 20~s \bi Not within: 2~s of Destination recognition \bi Clear of other speech: 4~s \bi Designed: the after-turn timing \\
    \addlinespace[2pt]\arrayrulecolor{black!18}\cmidrule(l{0pt}r{0pt}){1-3}\arrayrulecolor{black}\addlinespace[2pt]
    \textbf{Destination recognition}\par\vspace{1.5pt}\badge{Rule} & \bi \textbf{When:} the person is close to the destination. \bi \textbf{Then:} followed by Arrival confirmation. & \bi Close to the destination: within 6~m \bi Proxy: distance stands in for the destination coming into view \\
    \addlinespace[2pt]\arrayrulecolor{black!18}\cmidrule(l{0pt}r{0pt}){1-3}\arrayrulecolor{black}\addlinespace[2pt]
    \textbf{Route recall / user-led prompting}\par\vspace{1.5pt}\badge{Rule} & \bi \textbf{When:} familiar-route flag set before the session; steady walking; the next turn a short time away; no active hazard. \bi \textbf{Then:} arrows hidden; restored when off route or in the wrong direction, when the turn is passed, at the route end, or after a time limit; Decision-point guidance follows. & \bi Steady walking: speed $\geq$ 0.15~m/s, heading within 70$^{\circ}$ \bi Next turn: 8 to 20~s away \bi Arrows restored after: 20~s \\
    \addlinespace[2pt]\arrayrulecolor{black!18}\cmidrule(l{0pt}r{0pt}){1-3}\arrayrulecolor{black}\addlinespace[2pt]
    \textbf{User-initiated clarification}\par\vspace{1.5pt}\badge{Speech model} & \bi \textbf{When:} the person speaks. \bi \textbf{Then:} the speech model answers in conversation and can consult the camera view for questions about the surroundings; the person's audio is not passed to the model during protected system speech. & \bi End-of-speech silence: 350~ms \bi Voice-activity detection threshold (0 to 1): 0.9 (0.8 in the assessment videos; raised after the pre-deployment walk) \bi No separate trigger \\
    \addlinespace[2pt]\arrayrulecolor{black!18}\cmidrule(l{0pt}r{0pt}){1-3}\arrayrulecolor{black}\addlinespace[2pt]
    \textbf{Wellbeing / confidence}\par\vspace{1.5pt}\badge{Language model} & \bi \textbf{When:} a sustained stop or slow walking, or an explicit expression; on the route; not close to a turn. \bi \textbf{Then:} the model intervenes or defers, and is re-evaluated while it defers; kept clear of a hazard warning and of system speech; current state re-checked; ends when the person walks on. & \bi Stop: 8~s \bi Slow walking: 8~s at $\leq$ 0.12~m/s \bi Not within: 2.5~m of a turn \bi Re-evaluated every: 5~s \bi Clear after a hazard warning: 8~s \bi Clear after system speech: 3~s \bi Ends at a speed of: 0.2~m/s (the headset counts a stop below 0.08~m/s) \bi Designed: the 8~s threshold and the model judgement \\
    \addlinespace[2pt]\arrayrulecolor{black!18}\cmidrule(l{0pt}r{0pt}){1-3}\arrayrulecolor{black}\addlinespace[2pt]
    \textbf{Attention / distraction}\par\vspace{1.5pt}\badge{Language model} & \bi \textbf{When:} off route, and route-recovery speech already delivered. \bi \textbf{Then:} the model intervenes or defers, and is re-evaluated while it defers; re-checked that the person is still off route. & \bi Re-evaluated every: 5~s \bi Narrowed: covers distraction that takes the person off the route, as in one observed episode (Section 5.2) \\
    \addlinespace[2pt]\arrayrulecolor{black!18}\cmidrule(l{0pt}r{0pt}){1-3}\arrayrulecolor{black}\addlinespace[2pt]
    \textbf{Social navigation: proactive person warning}\par\vspace{1.5pt}\badge{Rule} & \bi \textbf{When:} a person intersecting or blocking the route corridor in a three-frame analysis. \bi \textbf{Then:} delivered as a hazard warning, with the same gate. & \bi As for Safety / hazard awareness \\
    \addlinespace[2pt]\arrayrulecolor{black!18}\cmidrule(l{0pt}r{0pt}){1-3}\arrayrulecolor{black}\addlinespace[2pt]
    \textbf{Social navigation: post-event teaching}\par\vspace{1.5pt}\badge{Rule} & \bi \textbf{When:} a person encounter has cleared and conversation time is available. \bi \textbf{Then:} offered soon after the encounter clears. & \bi Conversation time available: $\geq$ 15~s \bi Offered within: 10~s of the encounter clearing \\
    \addlinespace[2pt]\arrayrulecolor{black!18}\cmidrule(l{0pt}r{0pt}){1-3}\arrayrulecolor{black}\addlinespace[2pt]
    \textbf{Social-emotional engagement}\par\vspace{1.5pt}\badge{Rule} & \bi \textbf{When:} some time into the route, with no recent conversation, steady walking, time before the next navigation demand, and an interest configured. \bi \textbf{Then:} once per route; retried; Route recall goes first. & \bi Into the route: $\geq$ 10~s \bi No conversation for: 10~s \bi Steady walking: speed $\geq$ 0.15~m/s \bi Before the next navigation demand: $\geq$ 20~s \bi Retried every: 5~s \bi Designed: the once-per-route limit \\
    \addlinespace[2pt]\arrayrulecolor{black!18}\cmidrule(l{0pt}r{0pt}){1-3}\arrayrulecolor{black}\addlinespace[2pt]
    \textbf{Activity goal framing / reframing}\par\vspace{1.5pt}\badge{Rule} & \bi \textbf{When:} activity goal configured before the session. \bi \textbf{Then:} included in the route-start speech only. & \bi Narrowed: reframing during the walk was observed but not implemented \\
    \bottomrule
  \end{tabularx}
  \endgroup
\end{table*}

\subsection{Language-model selectors}
\label{app:selectors}

In the assessment source recordings the selector was \texttt{gemini-\allowbreak{}3.1-\allowbreak{}flash-\allowbreak{}lite} (14 judgements; median latency 1.46 s). In the First Use it was \texttt{gemma-\allowbreak{}4-\allowbreak{}31b} (16 judgements; median 0.67 s). The two system prompts, one per policy, were identical in both studies and are in the supplementary material. Temperature was 0, and output was limited to 96 tokens and constrained to JSON; for \texttt{gemini-\allowbreak{}3.1-\allowbreak{}flash-\allowbreak{}lite}, the thinking level was set to minimal. The user message was "Evaluate this adaptive support situation:" followed by one JSON object with the fields in Table~\ref{tab:app-selector-input}. Neither selector received camera images, audio or the person profile; conversation text could include the person's name when it had been spoken. The selector returns a decision, a reason code, a one-sentence explanation and the evidence fields it relied on; the supplementary material gives examples. An intervene decision is acted on only if the re-check at stage 3 still holds.

\begin{table*}[htbp]
  \caption{Fields of the selector input, grouped by the selector that receives them.}
  \label{tab:app-selector-input}
  \begingroup
  \footnotesize
  \setlength{\tabcolsep}{5pt}
  \renewcommand{\arraystretch}{1.06}
  \begin{tabularx}{\textwidth}{@{}>{\raggedright\arraybackslash}p{5.2cm}Y@{}}
    \toprule
    \textbf{Field} & \textbf{Content} \\
    \midrule
    \rowcolor{black!6}[0pt][0pt]
    \multicolumn{2}{@{}l@{}}{\rule{0pt}{12pt}\hspace{3pt}\textbf{Sent to both selectors}} \\[3pt]
    \texttt{policy\_candidate} & The candidate policy \\
    \addlinespace[2pt]
    \texttt{allowed\_decisions} & Intervene or defer \\
    \addlinespace[2pt]
    \texttt{recent\_10s\_navigation\_samples} & Up to six samples about 2 s apart: seconds ago, distance to the route, walking speed, seconds stopped \\
    \addlinespace[2pt]
    \texttt{recent\_conversation} & Up to the last four turns: speaker and text \\
    \addlinespace[2pt]
    \texttt{current\_navigation} & Off route, wrong direction, walking speed, seconds stopped. Wellbeing adds the distance to the next turn and the current instruction; Attention adds the distance to the route \\
    \addlinespace[4pt]
    \rowcolor{black!6}[0pt][0pt]
    \multicolumn{2}{@{}l@{}}{\rule{0pt}{12pt}\hspace{3pt}\textbf{Wellbeing / confidence only}} \\[3pt]
    \texttt{trigger\_reason} & Sustained stop, sustained low speed, or explicit expression \\
    \addlinespace[2pt]
    \texttt{recent\_10s\_events} & Events of the last 10 s: seconds ago, category, event, source, data (for example user spoke, user stopped, intervention delivered) \\
    \addlinespace[2pt]
    \texttt{previous\_wellbeing\_interventions} & Earlier wellbeing checks in the session \\
    \addlinespace[2pt]
    \texttt{constraints} & Do not diagnose; ask at most one short question; stop threshold of 8 s \\
    \addlinespace[4pt]
    \rowcolor{black!6}[0pt][0pt]
    \multicolumn{2}{@{}l@{}}{\rule{0pt}{12pt}\hspace{3pt}\textbf{Attention / distraction only}} \\[3pt]
    \texttt{off\_route\_seconds} & Time off the route \\
    \addlinespace[2pt]
    \texttt{route\_recovery\_support\_delivered} & Whether route-recovery speech had been delivered \\
    \bottomrule
  \end{tabularx}
  \endgroup
\end{table*}

\subsection{Visual monitoring and speech}
\label{app:vision}
\label{app:speech}

\textbf{Visual monitoring.} The visual monitoring model was \texttt{gemma-\allowbreak{}4-\allowbreak{}31b} in both studies. In the assessment recordings, about every 1.6 s it received three frames in time order: those nearest to 0.6 s and 0.3 s earlier, and the current frame. The spacing lets the model report how a hazard is changing (closing, stable or separating). The prompt was fixed and the same in both studies. The prompt lists the kinds of hazard to look for and asks the model to inspect a 60 cm corridor around the displayed route and to report a hazard as immediate only for a clear current conflict, so a place ahead of or beside the person is not reported as immediate.

\textbf{Speech.} All system speech was generated by a realtime speech-to-speech model; there was no pre-recorded audio. The model also held the conversation and could call a tool to consult the camera view when the person asked about the surroundings. Transcripts of the person's speech came from a separate transcription model (\texttt{gpt-4o-mini-transcribe}) through the same API. The speech model received the route context and the person profile for the session. For each intervention the Orchestrator sent an action with three parts: the content, either a message whose meaning must be kept or structured context such as the observed hazard; a per-policy instruction; and a delivery context giving the priority, the timing, whether the speech is protected from interruption and whether the conversation resumes afterwards. While protected speech played, the person's audio was not passed to the model. The per-policy instructions were identical in the two studies. For the First Use the session instructions also set a concise conversation mode (Section 7.1) and told the model to stay silent when the input was unclear.

\subsection{What each external service received}
\label{app:services}

Table~\ref{tab:app-services} lists what was sent to each external service. The speech model was accessed through OpenAI's Realtime API; its identifier is the one configured in the code, and the session logs record the provider only. The visual monitoring model was served by Cerebras in both studies. The selector was accessed through Google's Gemini API in the assessment source recordings and served by Cerebras in the First Use. All three providers are based overseas (Section 5.3). The server logs navigation events, visual evidence, policy candidates and their evaluation, the intervention selected and why, the approved utterance, client playback acknowledgements, and transcripts.

\begin{table*}[htbp]
  \caption{Data sent to each external service.}
  \label{tab:app-services}
  \begingroup
  \footnotesize
  \setlength{\tabcolsep}{5pt}
  \renewcommand{\arraystretch}{1.06}
  \newcommand{\bi}{\par\hangindent=0.95em\hangafter=1\relax\makebox[0.95em][l]{\rule[0.32ex]{0.3em}{0.3em}}}
  \begin{tabularx}{\textwidth}{@{}>{\raggedright\arraybackslash}p{2.2cm}>{\raggedright\arraybackslash}p{4.3cm}YY@{}}
    \toprule
    \textbf{Service} & \textbf{Model} & \textbf{Received} & \textbf{Not received} \\
    \midrule
    Speech & Realtime speech model and its transcription model & \bi The person's audio and transcripts \bi Route context and person profile \bi Orchestrator actions \bi Answers from the camera tool & \bi Camera images \bi Selector inputs \\
    \addlinespace[3pt]
    Selectors & \texttt{gemini-3.1-flash-lite} (assessment source recordings)\newline \texttt{gemma-4-31b} (First Use) & \bi Navigation samples \bi Recent events \bi The last four conversation turns as text & \bi Images \bi Audio \bi Person profile \\
    \addlinespace[3pt]
    Visual monitoring & \texttt{gemma-4-31b} & \bi Three camera frames per analysis \bi A question from the person when the camera tool was used & \bi Conversation history \bi Person profile \\
    \bottomrule
  \end{tabularx}
  \endgroup
\end{table*}

\subsection{Language-model judgements and the comparison rule}
\label{app:judgements}

Table~\ref{tab:app-judgements} summarises the 30 selector judgements and compares each with a simple rule fixed before the comparison: for Wellbeing, intervene on an explicit expression, otherwise defer if another intervention had been given in the previous 15 s, a wellbeing check in the previous 60 s, or the person had spoken in the previous 10 s; for Attention, intervene if the distance to the route grew over the preceding 10 s. In the six differences, the model kept earlier context twice (deferring at a plant the wearer had asked about), discounted a position jump once, and intervened three times where the rule would have waited. Four of the First Use Attention judgements were made at the start of a session, when the device's initial position lay outside the route (Section 7.4); they are excluded from Table~\ref{tab:enactment}. Without them the rule reproduces 21 of 26. Four of the seven judgements inside the rated clips were Wellbeing deferrals, one in Segment 4 and three in Segment 6; within 5 s of them, none, one, none and one of the ten raters (the same rater both times) had proposed a wellbeing check. The judgement that raters assessed directly (the Wellbeing check in Segment 4) is the intervention at 16.6~s of session A2 in the supplementary list; it followed a sustained-low-speed candidate, and the comparison rule gave the same decision.

\begin{table*}[htbp]
  \caption{The 30 selector judgements and their agreement with the comparison rule.}
  \label{tab:app-judgements}
  \footnotesize
  \begin{tabular}{llrrrr}
    \toprule
    \textbf{Study} & \textbf{Policy} & \textbf{Judgements} & \textbf{Intervene} & \textbf{Defer} & \textbf{Same as rule} \\
    \midrule
    Assessment recordings & Wellbeing / confidence & 13 & 5 & 8 & 10 \\
    Assessment recordings & Attention / distraction & 1 & 1 & 0 & 1 \\
    First Use & Wellbeing / confidence & 6 & 2 & 4 & 5 \\
    First Use & Attention / distraction & 10 & 9 & 1 & 8 \\
    \midrule
    \textbf{Total} & & \textbf{30} & \textbf{17} & \textbf{13} & \textbf{24} \\
    \bottomrule
  \end{tabular}
\end{table*}

\subsection{What raters were told}
\label{app:raters}

The SW Assessment application played the following narrated texts, which were also shown on screen. The first two opened the session and the third introduced Phase 2. The first name is replaced here.

\textit{Introduction of the person.}
\begin{quote}
Before we begin, here is some background about [name]. He prefers warm, concise conversations and enjoys fishing. He went fishing yesterday but did not catch anything.
\end{quote}

\textit{Situation and task (Phase 1).}
\begin{quote}
[name] is travelling from Here to the Library to participate in weekly events. The route is familiar. While watching, press I would provide support now whenever you would say or do something to help. Explain each point using voice or text. After all seven videos, you will review the system responses.
\end{quote}

\textit{Transition to Phase 2.}
\begin{quote}
You have finished reviewing all seven clean videos and making your own support decisions. Next, you will watch the same situations with the system's visual and spoken responses. For each response, decide whether the intervention was necessary, whether its timing, wording, and type of support were appropriate, and explain what you would change when needed. Select Begin system review when you are ready.
\end{quote}

Nothing further was narrated before individual videos or checkpoints. A "View context" button at the top right of the page, which the instructions did not mention, repeated the person's profile, the destination and the route familiarity when pressed, and showed one activity-goal line that differed between videos, left over from an earlier design of the application. Section 6.2 reports how it was used.
\subsection{AI tools used in the research}
\label{app:aiuse}

Apart from the models that are part of the system, we used two AI coding assistants, Claude Code (Anthropic) and Codex (OpenAI). We designed the architecture, the components and their responsibilities, and specified each policy, and developed the code with the assistants: the headset application and the server, the assessment web application, the coding and audit tools, and the scripts that compute the counts and percentages in Sections 6 and 7, including the rule comparison in Section 7.4. The assistants generated code to these specifications, and we tested the prototype before each study. Coding and classification were done by hand: the episodes were classified by watching each recording in the coding tool, the raters' proposals from what each rater recorded, and the audit sample one marker at a time in a web form. During the revision we used an assistant to recompute the reported numbers from the raw data and logs and compare them with the manuscript; we examined every difference and decided each correction. The tools did not generate or alter study data.

\end{document}